%% file: main.tex
\PassOptionsToPackage{hyphens}{url}
\documentclass[sigconf, screen, pbalance]{acmart}

\setcopyright{none}
\renewcommand\footnotetextcopyrightpermission[1]{}

\usepackage{graphicx}
\usepackage{array}
\usepackage{acronym}
\usepackage{tikz}
\usetikzlibrary{positioning,arrows.meta,fit,backgrounds,calc}

\input{tex/0_vars}

\begin{document}

\title{A Ray-Tracing GPU Simulator Calibrated Through LLM Agents}

\author{Raul Taranco}
\orcid{0000-0002-1564-4365}
\affiliation{\institution{Huawei Technologies}\city{Zurich}\country{Switzerland}}
\email{raul.taranco@h-partners.com}
\author{Antonio Gonz\'alez}
\orcid{0000-0002-0009-0996}
\affiliation{\institution{Universitat Polit\`ecnica de Catalunya}\city{Barcelona}\country{Spain}}
\email{antonio@ac.upc.edu}

\begin{abstract}
\input{tex/0_abstract}
\end{abstract}

\maketitle
\hypersetup{pdfauthor={Raul Taranco, Antonio Gonzalez}}
\fancyhead{}
\acresetall

\input{tex/1_introduction}
\input{tex/2_background}
\input{tex/3_arcosim}

\input{tex/4_methodology}
\input{tex/5_setup}
\input{tex/6_evaluation}
\input{tex/7_related_work}
\input{tex/8_conclusions}
\begin{acks}
This work was supported by the ICREA Academia program and by grants PID2020-113172RB-I00 and PID2024-155476OB-I00,
funded by MCIU/AEI/\allowbreak 10.13039/\allowbreak 501100011033, FEDER/UE and ESF+.
\end{acks}

\bibliographystyle{ACM-Reference-Format}
\setlength{\bibsep}{0pt plus 1pt minus 0.5pt}
\bibliography{refs}

\end{document}

%% file: tex/0_vars.tex
\newcommand{\name}{ArcoSim}
\newcommand{\vsim}{Vulkan-Sim}
\newcommand{\tracer}{ArcoTracer}
\newcommand{\card}{RTX~3070~Ti Laptop GPU}

\newcommand{\cfgUP}{\mbox{Vulkan-Sim}}

\acrodef{BVH}{bounding volume hierarchy}
\acrodefplural{BVH}[BVHs]{bounding volume hierarchies}
\acrodef{BLAS}{bottom-level acceleration structure}
\acrodefplural{BLAS}[BLASes]{bottom-level acceleration structures}
\acrodef{TLAS}{top-level acceleration structure}
\acrodef{RT}{ray-tracing}
\acrodef{SM}{streaming multiprocessor}
\acrodef{TPC}{texture processing cluster}
\acrodef{CTA}{cooperative thread array}
\acrodef{LLM}{large language model}
\acrodef{PTX}{Parallel Thread Execution}
\acrodef{SASS}{NVIDIA's native shader assembly}
\acrodef{MAPE}{mean absolute percentage error}

\definecolor{arco}{HTML}{1A3FA6}

\tikzset{rtnum/.style={circle, fill=black, text=white, font=\fontsize{5.5}{5.5}\selectfont\bfseries,
  inner sep=0.3pt, minimum size=2.4mm}}
\newcommand{\rtstep}[1]{\tikz[baseline=(n.base)]\node[rtnum] (n) {#1};}
\tikzset{loopnum/.style={circle, draw, line width=0.3pt, fill=white, font=\fontsize{7}{7}\selectfont\bfseries,
  inner sep=0pt, minimum size=2.8mm}}
\newcommand{\loopstep}[1]{\tikz[baseline=(n.base)]\node[loopnum] (n) {#1};}

\input{tex/0_numbers}

%% file: tex/0_numbers.tex
\newcommand{\vsimSlope}{2.58}  %
\newcommand{\vsimCorr}{95.7\%}  %
\newcommand{\vsimTunedSlope}{0.88}  %
\newcommand{\vsimSpecSlope}{1.5}  %
\newcommand{\numVsimPapers}{six}  %

\newcommand{\imageChecks}{40}  %
\newcommand{\nearestNodeCut}{15--21\%}  %
\newcommand{\vkminiDiff}{0.18}  %

\newcommand{\warpCardOneRay}{524}  %
\newcommand{\laneCostAll}{6948}  %
\newcommand{\anyhitUpCost}{50}  %
\newcommand{\callUpCost}{100}  %
\newcommand{\nodeCacheSectors}{40}  %

\newcommand{\rtMaxRays}{128}  %
\newcommand{\ltwoReturnBytes}{29.4}  %
\newcommand{\dramActNs}{4.6}  %
\newcommand{\dramFitErr}{3.3\%}  %
\newcommand{\warpsCardSM}{12}  %
\newcommand{\fullWarpsCardSM}{four}  %
\newcommand{\halfWarpsCardSM}{eight}  %
\newcommand{\nodeCacheCardLines}{9}  %
\newcommand{\nodeCacheHeldMaxLines}{12}  %
\newcommand{\nodeCacheLostLines}{43}  %
\newcommand{\lOneLinesCard}{704}  %
\newcommand{\lOneDataKB}{88}  %
\newcommand{\lOneBlockKB}{128}  %

\newcommand{\numScenes}{58}  %
\newcommand{\numLumiSuite}{16}  %

\newcommand{\sceneSpp}{2}  %
\newcommand{\sceneBounces}{16}  %

\newcommand{\numMicroCases}{71}  %
\newcommand{\numMicroCasesAgents}{46}  %
\newcommand{\clockSM}{915}  %
\newcommand{\clockMem}{7001}  %

\newcommand{\calibWeeks}{seven}  %

\newcommand{\numLumiProg}{16}  %
\newcommand{\mapeLumiProgUP}{270\%}  %
\newcommand{\ptileLumiProgUP}{523\%}  %
\newcommand{\ratioLumiProgUPMin}{1.4}  %
\newcommand{\ratioLumiProgUPMax}{9.5}  %
\newcommand{\mapeLumiProgA}{16.5\%}  %
\newcommand{\ptileLumiProgA}{26.5\%}  %
\newcommand{\numRtPerfMemScenes}{four}  %
\newcommand{\rtPerfMemCutMin}{21.3\%}  %
\newcommand{\rtPerfMemCutMax}{79.9\%}  %
\newcommand{\numRtPerfMemUnder}{three}  %
\newcommand{\numAnimFrames}{30}  %
\newcommand{\mapeAnimA}{4.4\%}  %
\newcommand{\mapeGltfLoA}{10.1\%}  %
\newcommand{\numGltf}{57}  %
\newcommand{\mapeGltfA}{7.2\%}  %
\newcommand{\ptileGltfA}{15.6\%}  %
\newcommand{\numGltfTest}{44}  %
\newcommand{\mapeGltfTestA}{5.3\%}  %
\newcommand{\mapeGltfTestScenesA}{6.2\%}  %

\newcommand{\numCandidates}{125}  %
\newcommand{\numCandDropped}{39}  %
\newcommand{\numCandKept}{86}  %
\newcommand{\numLumiDrift}{13}  %
\newcommand{\mapeLumiDriftUPHi}{339\%}  %
\newcommand{\mapeLumiProgBeforeBvh}{43.5\%}  %
\newcommand{\mapeLumiProgAfterBvh}{13.9\%}  %
\newcommand{\ltwoRayErrVsim}{14.0\%}  %
\newcommand{\dramRayErrVsim}{24.5\%}  %
\newcommand{\stallWrongVsim}{37.1\%}  %
\newcommand{\ltwoRayErrFinal}{7.2\%}  %
\newcommand{\dramRayErrFinal}{7.5\%}  %
\newcommand{\stallWrongFinal}{6.4\%}  %
\newcommand{\numStallScenes}{48}  %
\newcommand{\costLlmK}{12}  %
\newcommand{\costActiveWeeks}{3.3}  %
\newcommand{\costSertJobsK}{64}  %
\newcommand{\speedChainTime}{7.3$\times$}  %
\newcommand{\speedChainMem}{3.1$\times$}  %
\newcommand{\numFuncFixes}{17}  %
\newcommand{\raysLbnUP}{10.6\%}  %
\newcommand{\raysLbnMaxUP}{81.5\%}  %
\newcommand{\raysLbnFinal}{0.3\%}  %
\newcommand{\raysLbnMaxFinal}{2.1\%}  %
\newcommand{\worstScene}{Sun Temple}  %
\newcommand{\worstSceneErr}{1.24$\times$}  %
\newcommand{\cardSeMax}{3.0\%}  %

\newcommand{\mfFrames}{30}  %
\newcommand{\mfScenes}{four}  %
\newcommand{\frameVariation}{34.4\%}  %
\newcommand{\mfMapeA}{6.0\%}  %
\newcommand{\mfUnderLo}{1.1\%}  %
\newcommand{\mfUnderHi}{8.2\%}  %
\newcommand{\mfErrSdLo}{3.7\%}  %
\newcommand{\mfErrSdHi}{5.3\%}  %
\newcommand{\mfGpuCvRestLo}{3.5\%}  %
\newcommand{\mfGpuCvRestHi}{5.4\%}  %
\newcommand{\warpArcoOneRay}{648}  %
\newcommand{\laneArcoAll}{5486}  %
\newcommand{\laneUfourOne}{397}  %
\newcommand{\laneUfourAll}{399}  %

\newcommand{\speedupUP}{7.8$\times$}  %
\newcommand{\speedupUPMin}{1.1$\times$}  %
\newcommand{\speedupUPMax}{67$\times$}  %
\newcommand{\memUP}{3.3$\times$}  %
\newcommand{\memUPMin}{2.1$\times$}  %
\newcommand{\memUPMax}{6.8$\times$}  %
\newcommand{\numSpeedScenes}{16}  %
\newcommand{\perfHostCpu}{AMD EPYC 7763}  %

\newcommand{\numGltfOrca}{4}  %

\newcommand{\cardTraceWhole}{642}  %
\newcommand{\cardTraceCont}{1766}  %
\newcommand{\triCardOne}{2294}  %
\newcommand{\triUfourOne}{423}  %
\newcommand{\triArcoOne}{2285}  %
\newcommand{\triCardSixtyfour}{5088}  %
\newcommand{\triUfourSixtyfour}{1494}  %
\newcommand{\triArcoSixtyfour}{4859}  %
\newcommand{\anyhitCardCost}{789}  %
\newcommand{\anyhitArcoCost}{585}  %
\newcommand{\portCardA}{3284}  %
\newcommand{\portCardB}{4699}  %
\newcommand{\portArcoA}{2928}  %
\newcommand{\portArcoB}{4760}  %
\newcommand{\portUfourA}{690}  %
\newcommand{\portUfourB}{690}  %
\newcommand{\arcoTraceWhole}{651}  %
\newcommand{\arcoTraceCut}{1550}  %

\newcommand{\slowSceneHours}{8}  %
\newcommand{\rtIssueSMs}{2}  %
\newcommand{\rtCostInstance}{0.73}  %
\newcommand{\rtCostTriangle}{0.94}  %
\newcommand{\rtCostRay}{4.3}  %
\newcommand{\rtCostHit}{3.5}  %
\newcommand{\rtRayLatency}{167}  %
\newcommand{\rtCallLatency}{243}  %
\newcommand{\rtContLatency}{414}  %
\newcommand{\rtLaunchLatency}{17960}  %

\newcommand{\numSMs}{46}  %
\newcommand{\warpThreads}{32}  %

%% file: tex/0_abstract.tex
Real-time ray tracing has turned the GPU's \ac{RT} hardware into an active topic of architecture research. \vsim{}, the public cycle-level simulator of Vulkan ray tracing, made much of this research possible. Since 2023, at least \numVsimPapers{} papers at major architecture conferences have built on it. However, its \ac{RT} unit models hardware that NVIDIA does not document. Thus, its users cannot tell how closely each mechanism follows a real GPU. Its standard workloads also come from LumiBench, a fixed set of static scenes simplified to run on \vsim{}.

This paper presents \name{}, a ray-tracing GPU simulator built on \vsim{} and calibrated against a real GPU. With our path tracer for glTF, the standard 3D format, \name{} simulates multi-frame animated graphics applications (e.g., games). Its functional model follows the Vulkan specification, so it traces as many rays as the GPU, to within \raysLbnFinal{} on average.

For the timing model, we target an NVIDIA \card{} as a case study, measure its \ac{RT} pipeline with microbenchmarks and model the mechanisms they reveal. The measurements suggest that the \ac{RT} core takes individual rays from many warps and that pairs of \acp{SM} share a resource that limits traversal. We calibrate \name{} in a loop in which \ac{LLM} agents propose model changes and diagnose errors. We test each change on private workloads withheld from them. To our knowledge, \name{}'s \ac{RT} unit is the first built from measurements of a commercial \ac{RT} core and validated against it.

Our evaluation shows that on LumiBench at $128\times128$, the resolution that its authors simulate, \vsim{} with this GPU's public specifications predicts frame cycles with an average error of \mapeLumiProgUP{}, compared to \mapeLumiProgA{} for \name{}. \name{} is \speedupUP{} faster, which makes larger frames practical. At $256\times256$, its average error is \mapeGltfA{} on \numGltf{} public glTF scenes from LumiBench, 3D model collections and games, and \mapeAnimA{} on an animated scene of \numAnimFrames{} frames.

%% file: tex/1_introduction.tex
\section{Introduction}\label{sec:introduction}

Ray tracing (\acs{RT})\acused{RT} is a computer graphics technique that renders an image by tracing rays of light from the camera through a scene and coloring each pixel by the surfaces that its rays hit. Because it models how light travels, it captures physically accurate shadows, reflections and refractions and produces more realistic images than rasterization, the technique that real-time graphics has long relied on~\cite{nvidiaTuring2018}. Its cost, however, long kept it out of real-time graphics. Since Turing, NVIDIA's RTX GPUs have accelerated ray tracing in hardware with \ac{RT} cores, which made real-time ray tracing possible in commercial games~\cite{nvidiaTuring2018,nvidiaAmpere2020,nvidiaAda2022}. These dedicated units run the traversal, which searches the scene's \ac{BVH}, a tree of bounding boxes, for the triangles that each ray hits. Beyond graphics, prior work has shown that these units can also accelerate neighbor search~\cite{zhuRTNN2022,nagarajanRTkNNS2023}, spatial joins~\cite{gengRayJoin2024} and index lookups~\cite{hennebergRTIndeX2023}.

Researchers evaluate proposals for these units mainly with \vsim{}~\cite{saedVulkanSim2022}, the reference ray-tracing simulator in academia. \vsim{} adds an \ac{RT} unit to GPGPU-Sim~\cite{bakhodaGPGPUSim2009} and runs LumiBench~\cite{liuLumiBench2023}, a benchmark suite of fixed 3D scenes from the same group. Since 2023, at least \numVsimPapers{} papers at ISCA, MICRO, HPCA and ASPLOS have used \vsim{}~\cite{chouTreelet2023,haTTA2024,treeletAccelRT2025,coopRT2025,grtx2026,ttp2026}. Its authors provide the \ac{RT} unit as a baseline for researchers to improve~\cite{saedVulkanSim2022}.

However, refining such a baseline to make it closer to actual hardware is laborious. It takes sustained validation against hardware, in which each error leads to a hypothesis about the hardware, an experiment that tests it and a model change. Mature simulators have received this effort over many years. gem5~\cite{binkertGem52011,lowepowerGem52020} serves a broad CPU community, and many researchers and institutions have calibrated and validated its models~\cite{butkoAccuracy2012,gutierrezSources2014,walkerHardwareValidated2018,akramValidation2019}. GPGPU-Sim received such efforts from Accel-Sim~\cite{khairyAccelSim2020} and from Huerta et al.~\cite{huertaDissecting2025}, who reverse-engineered the cores of recent NVIDIA GPUs and modeled them. \ac{RT} hardware, in contrast, is an emerging topic with a still-growing academic community. NVIDIA also does not document many of the features that an accurate model of its \ac{RT} cores needs, which makes such a model costly to build. These unknowns stood in the way when \vsim{}'s authors tried to validate their model~\cite{saedVulkanSim2022}.

Without such validation, the distance between a baseline and commercial GPUs stays unknown and can change with each new generation. \vsim{}'s authors found that their simulator tracks an RTX~2080~SUPER with a correlation of \vsimCorr{}, but that the GPU takes \vsimSlope{} times the simulated cycles. In a separate study that matched more parameters to this GPU, they brought this factor to \vsimTunedSlope{} with one warp (\warpThreads{} threads that execute together) in the \ac{RT} unit instead of four~\cite{saedVulkanSim2022}. With the public specifications of our newer Ampere GPU, \vsim{} simulates \ratioLumiProgUPMin{} to \ratioLumiProgUPMax{} times the GPU's cycles on LumiBench. Even a close fit of total cycles does not show that the mechanisms beneath it are right, because errors in different parts of a model can cancel, as we observed in our own calibration (Section~\ref{sec:eval_ablation}). As Desikan et al.~\cite{desikanMeasuring2001} found for CPU simulators, the error of an unvalidated simulator can exceed the gains of new architecture ideas, so some conclusions of design studies may change on a validated model.

The rapid rise of \ac{LLM} agents may change this situation. Recent agents write simulators~\cite{xiaSimulatorCoder2026}, explore design spaces~\cite{fuGem52025,guptaArchAgent2026} and align a CPU model with its RTL~\cite{cuiCHIA2026}. Such agents can take on the laborious work of validating a simulator, which opens an opportunity for an emerging field such as ray tracing to sustain a high-quality simulator with less manual effort. This paper takes a first step in this direction.

We present \name{}, a ray-tracing GPU simulator that extends \vsim{} and improves both its functional and its timing model with the help of an agentic loop. Its refined functional model follows the Vulkan specification, the same specification that GPU drivers implement. As a result, \name{} traces as many rays as the GPU, to within \raysLbnFinal{} on average.

As a case study, we calibrate the timing model against an NVIDIA \card{}, which we treat as a black box. Microbenchmarks vary its inputs one mechanism at a time, and the outputs let us infer what happens inside. \ac{LLM} agents run these experiments and propose hypotheses about the mechanisms. Because the GPU is undocumented and its measurements are noisy, we keep the simplest model that is consistent with them, which we expect to come closest to the GPU's actual design. We test proposed changes on private workloads that we withhold from the agents. We also review each change offline after it lands, and roll back or fix one whose mechanism does not hold up. To our knowledge, \name{}'s \ac{RT} unit is the first built from measurements of a commercial \ac{RT} core and validated against it.

A simulator also needs workloads, and the standard ones for \vsim{} come from LumiBench. Its scenes, which its authors simplified to run on \vsim{}~\cite{liuLumiBench2023}, are built into its source code, so adding or changing a scene requires changing the code. Each run also renders one static frame, whereas a game renders a sequence of frames. We therefore also present \tracer{}, a Vulkan path tracer for glTF~\cite{khronosGLTF2017}, the standard format for 3D scenes. \tracer{} renders scenes from any source, including animated game sequences, which \vsim{} cannot run.

Our evaluation shows that on LumiBench at $128\times128$, the resolution that its authors simulate to keep simulation time reasonable~\cite{liuLumiBench2023}, \vsim{} predicts frame cycles with an average error of \mapeLumiProgUP{}, compared to \mapeLumiProgA{} for \name{} (Section~\ref{sec:eval_lumibench}). \name{} also simulates a frame \speedupUP{} faster than \vsim{} on average and needs \memUP{} less memory (Section~\ref{sec:eval_perf}), which makes larger frames practical. With \tracer{}, we extend this validation at $256\times256$ beyond LumiBench's own program. We exported LumiBench's scenes to glTF, collected scenes from public datasets, and created animated scenes from open-source games and demos built with the Godot engine~\cite{godotEngine}. On these \numGltf{} scenes, \name{}'s average error is \mapeGltfA{}. Over \numAnimFrames{} consecutive frames of an animated scene from the public datasets, it is \mapeAnimA{}.

To sum up, this paper makes the following contributions:
\begin{itemize}
\item We present \name{}, whose functional model follows the Vulkan specification and traces as many rays as the GPU.
\item We characterize this GPU's \ac{RT} pipeline with microbenchmarks and model it.
\item We calibrate \name{} in a loop in which \ac{LLM} agents propose changes that we test on private workloads and review.
\item We present \tracer{}, a Vulkan path tracer that renders glTF scenes and animated sequences, and a pool of scenes for it.
\end{itemize}
We will release \name{}, \tracer{}, the microbenchmarks, the calibration scripts and the scenes as open-source repositories.

%% file: tex/2_background.tex
\section{Background and Motivation}\label{sec:background}\label{sec:motivation}

We first briefly review how an RTX GPU traces rays and how \vsim{} models it. We then show, with measurements on our GPU, where the simulator departs from the GPU in work, timing and workloads. Table~\ref{tab:terms} lists the terms that we use.

\subsection{Ray Tracing on RTX GPUs}\label{sec:bck_vulkan}\label{sec:bck_rthw}

\begin{figure*}[t]
\centering
\input{figures/fig_rtpipe}
\Description{ }
\caption{Ray tracing on an RTX GPU. The circled numbers mark what NVIDIA does not document, numbered as in Fig.~\ref{fig:rtmodel}.}
\label{fig:rtpipe}
\end{figure*}
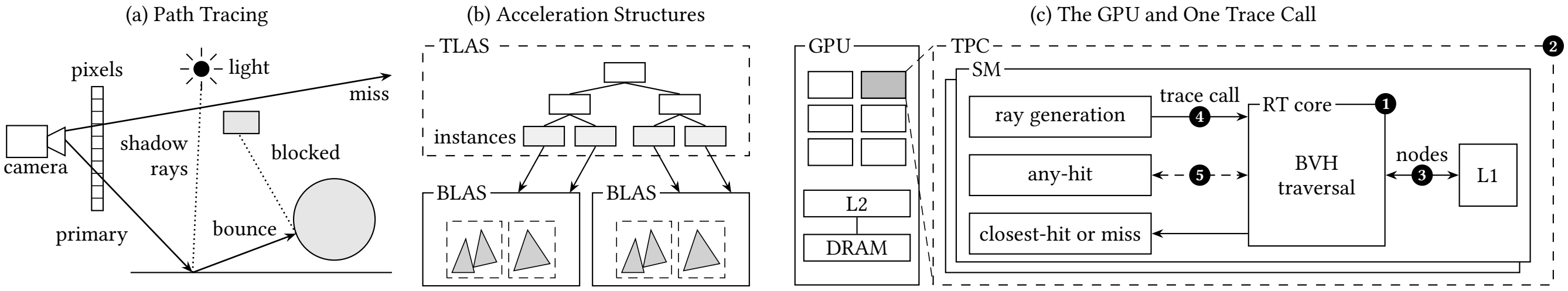

Ray tracing renders an image by following light backward from the camera (Fig.~\ref{fig:rtpipe}a). For each pixel, a primary ray leaves the camera through the pixel and finds the nearest surface that it hits. A path tracer such as ours then traces a new ray, a bounce, from that point in a direction that depends on the material properties of the hit surface, so that the path of rays gathers the light that reaches the pixel. These bounces gather the indirect light. For the direct light, the path tracer also traces a shadow ray from each hit toward a light, which only tests whether another object blocks it. A path ends when it leaves the scene or after a fixed number of bounces.

\begin{table}[b]
\caption{Terms used in this paper.}
\label{tab:terms}
\centering\footnotesize\setlength{\tabcolsep}{3pt}
\begin{tabular}{@{}lp{0.74\linewidth}@{}}
\toprule
\textbf{Term} & \textbf{Meaning} \\
\midrule
Trace call & a shader's call (\texttt{traceRayEXT}) that casts one ray per thread \\
Warp, lane & 32 threads that execute together, and one of these threads \\
\acs{CTA} & a group of warps that one \acs{SM} runs (\acl{CTA}) \\
\acs{SM}, \acs{TPC} & the GPU's core, and a pair of \acsp{SM} (\acl{TPC}) \\
\acs{RT} core, unit & NVIDIA's traversal hardware, and a simulator's model of it \\
\acs{RT} pipeline & the path from a trace call to its hit or miss shader \\
\acs{BLAS}, \acs{TLAS} & trees of boxes over the triangles of a mesh, and over instances \\
Candidate & a triangle that a ray intersects during traversal \\
Any-hit shader & a shader that accepts or rejects a non-opaque candidate \\
Continuation & the code after a trace call, which runs when the call returns \\
Node cache & the \acs{RT} core's cache of tree nodes, in front of the L1 \\
\bottomrule
\end{tabular}
\end{table}

Vulkan, the Khronos Group's low-level graphics and compute API, exposes this algorithm through ray-tracing extensions that add a pipeline of shaders~\cite{khronosVulkanRT2020}. Developers write shaders, small programs that the driver compiles for the GPU. In a shader, a trace call casts one ray and finds the nearest surface that it hits.

A scene describes its surfaces as meshes of small triangles. It can hold millions of them, but a ray hits only a few, so testing every triangle would waste millions of tests per ray. To skip most of these tests, the application asks the driver to build acceleration structures in two levels (Fig.~\ref{fig:rtpipe}b). A \ac{BLAS} holds the triangles of one mesh (e.g., an object). A \ac{TLAS} holds instances, each a \ac{BLAS} with a transform, a mask and flags, so that a mesh can appear many times in a scene. The driver chooses their layout, usually a \ac{BVH}, a tree of bounding boxes with triangles at its leaves. Traversal starts in the \ac{TLAS} and enters each \ac{BLAS} that the ray reaches. It fetches a \ac{BVH} node and runs a box test on each of its children, which checks whether the ray enters the child's box. It descends only into the boxes that the ray enters, so a missed box removes all its triangles from the search. At a leaf, a triangle test checks whether the ray hits each triangle. It keeps the nearest hit and skips every box beyond it. Ray flags and instance masks also let a ray skip certain geometry, such as triangles that face away from it (face culling).

The ray-tracing pipeline runs several kinds of shaders before, during and after a traversal (Fig.~\ref{fig:rtpipe}c). For each frame, the application dispatches a ray-generation shader, which the GPU launches once per pixel. In path tracing, this shader makes one trace call for each ray of its pixel's path, primary, bounce or shadow. During traversal, a triangle that the ray intersects is a candidate. If the candidate is not opaque, as in foliage whose texture is transparent in places (alpha-tested), an any-hit shader decides whether to accept it or let the ray through. After traversal, the closest-hit shader runs for the nearest accepted hit, or the miss shader if there is none. The work of a frame thus depends on flags, masks and the rules of these shaders, not only on the geometry.

NVIDIA's RTX GPUs split this work between two units. Each \ac{SM} runs the shaders in warps of 32 threads (lanes), grouped into \acp{CTA}. A warp's threads execute together, so its trace call sends up to 32 rays to the \ac{SM}'s \ac{RT} core, which runs the traversal. The core fetches nodes, runs box and triangle tests and returns a hit or miss~\cite{nvidiaTuring2018,burgessRTX2020,nvidiaAmpere2020}. We call a simulator's model of an \ac{RT} core an \ac{RT} unit. Fig.~\ref{fig:rtpipe}c shows one \ac{SM} of a \ac{TPC}~\cite{nvidiaAmpere2020}.

Academic simulators must model many details that NVIDIA does not publicly document. Five of them concern the \ac{RT} pipeline. How does the core process the rays of a warp's trace call (\rtstep{1})? What do the two \acp{SM} of a \ac{TPC} share (\rtstep{2})? How are \ac{BVH} nodes laid out and cached (\rtstep{3})? How does the driver compile a trace call (\rtstep{4})? How does the core hand a candidate to an any-hit shader (\rtstep{5})? The caches and DRAM that serve the core raise further questions. Like prior work on earlier NVIDIA GPUs~\cite{wongDemystifying2010,jiaDissectingTuring2019}, we study them with microbenchmarks and observe the GPU through its timers, the code that its driver compiles and its performance counters. Unlike that work, we automate the study with \ac{LLM} agents, which run the microbenchmarks and propose hypotheses about the mechanisms.

\subsection{\vsim{} and LumiBench}\label{sec:bck_vsim}

\vsim{}~\cite{saedVulkanSim2022} models this pipeline on GPGPU-Sim~\cite{bakhodaGPGPUSim2009}. Its released configuration describes a Turing GPU, the first generation with \ac{RT} cores. The authors compared it with an RTX~2080 SUPER of the same generation. It uses Mesa's software driver, lavapipe~\cite{mesaLavapipe}, to build the acceleration structures on the host and to translate the shaders to \ac{PTX}, which GPGPU-Sim executes. It models the L1 and L2 data caches in 32-byte sectors, as Accel-Sim does~\cite{khairyAccelSim2020}, and adds an \ac{RT} unit to each \ac{SM}. The unit charges a fixed latency per box and triangle test and makes a modeling assumption for each of the five questions. It holds up to four warps in the released configuration (\rtstep{1}) and works independently of the units of other \acp{SM} (\rtstep{2}). In that configuration, it keeps no node cache and reads each node through the \ac{SM}'s L1, once for all the rays of a warp that visit it (\rtstep{3}). A trace call is a single instruction for the warp that issues it (\rtstep{4}), and the any-hit, closest-hit and miss shaders run as function calls after the traversal ends (\rtstep{5}).

LumiBench~\cite{liuLumiBench2023}, a fork of the RayTracingInVulkan renderer, provides \vsim{}'s workloads. Its \numLumiSuite{} scenes are hard-coded in its source. Each object has its own \ac{BLAS}, without the instancing that games use for repeated objects.

\begin{table}[b]
\caption{Functional differences that \name{} removes.}
\label{tab:functional}
\centering\footnotesize
\begin{tabular}{@{}>{\raggedright\arraybackslash}p{0.45\linewidth}>{\raggedright\arraybackslash}p{0.51\linewidth}@{}}
\toprule
\textbf{Difference} & \textbf{Effect} \\
\midrule
Culling flags and masks ignored & rays hit triangles that must be skipped \\\addlinespace[1pt]
Any-hit reads the closest hit's instance & rays that should hit can miss \\\addlinespace[1pt]
Non-watertight box and triangle tests & double hits and misses on shared edges and split planes \\
\addlinespace[1pt]
Children visited in stored order & closest-hit rays visit nodes that nearest-first order skips (\nearestNodeCut{} of their visits), and occlusion rays can end at another hit \\\addlinespace[1pt]
Farther hits fetch no triangle & memory traffic undercounted \\
\bottomrule
\end{tabular}
\end{table}

\subsection{\texorpdfstring{Three Gaps in Ray-Tracing Simulation}{Three Gaps in Ray-Tracing Simulation}}\label{sec:mot_functional}\label{sec:mot_timing}\label{sec:mot_frames}

To see how far a baseline is from commercial hardware, we compare \vsim{} with our GPU. The comparison shows three gaps, in the work that a simulation performs, in where its cycles go and in the workloads that it runs.

Functional differences change the work. A simulated ray tracer can differ functionally from the GPU in more ways than a simulated compute kernel, because the result of a trace call depends on traversal order, flags, masks and shader semantics. Several such differences do not show up in the rendered image. Table~\ref{tab:functional} lists those that we found in \vsim{} and removed in \name{}. All five change how many rays the simulator traces, how many nodes and triangles it fetches, or how many shaders it runs. Thus, they also change the requests that the caches receive.

The timing differs as well. When \vsim{}'s authors configured it from the public specifications of an RTX~2080 SUPER, the simulated GPU was \vsimSpecSlope{} times faster than the real one~\cite{saedVulkanSim2022}. We have access to an Ampere GPU, so we configure \vsim{} for it the same way, as a researcher with another GPU would (Section~\ref{sec:methodology}). In contrast, on LumiBench's own program at $128\times128$, \vsim{} simulates \ratioLumiProgUPMin{} to \ratioLumiProgUPMax{} times our GPU's cycles. Its error also changes from scene to scene, which points to mechanisms that respond to rays differently from the GPU's. One candidate is the memory path of its \ac{RT} unit. On \numRtPerfMemScenes{} of these scenes, \vsim{}'s option that completes the unit's memory accesses at once removes \rtPerfMemCutMin{} to \rtPerfMemCutMax{} of the frame cycles at the same instruction count, more than the whole excess on \numRtPerfMemUnder{} of them.

Finally, \vsim{}'s workloads differ from those of games. A LumiBench run renders one static frame, usually without textures. A game fetches compressed textures at several resolutions, interrupts traversal with any-hit shaders at alpha-tested foliage and fences, and updates the \acp{BLAS} of its animated characters every frame. Above all, a game renders a sequence of frames, which adds time to the workload. Consecutive frames show much of the same scene, so a renderer or the hardware can reuse work across frames, for instance by refitting an acceleration structure rather than rebuilding it~\cite{khronosVulkanRT2020}. Time also changes the cost of each frame. In our animated scenes, the cycles of neighboring frames differ by up to \frameVariation{} on the GPU (Section~\ref{sec:eval_multiframe}), so one frame does not represent the sequence.

\name{} closes these three gaps. Microbenchmarks, private workloads and \ac{LLM} agents keep its model close to what the GPU lets us measure. Our path tracer, \tracer{}, brings glTF scenes from any source to \name{}, including frame sequences that we capture from Godot games. Together, they open \ac{RT} hardware research to game scenes and to techniques that reuse work across frames, on a model validated against a commercial GPU.

%% file: figures/fig_rtpipe.tex
\begin{tikzpicture}[x=1mm, y=1mm,
  font=\footnotesize, >={Stealth[length=1.3mm]},
  blk/.style={draw, line width=0.4pt, align=center, inner sep=0pt},
  node/.style={draw, line width=0.4pt, minimum width=4.6mm, minimum height=2.2mm, inner sep=0pt},
  frame/.style={draw, line width=0.4pt},
  tag/.style={fill=white, inner xsep=1pt, inner ysep=0.4pt, anchor=west},
  txt/.style={inner sep=0.6pt},
  tri/.style={draw, line width=0.3pt, fill=black!18},
  obj/.style={draw, line width=0.4pt, fill=black!10},
  flow/.style={line width=0.4pt},
  ray/.style={->, line width=0.5pt},
  shadow/.style={line width=0.5pt, densely dotted},
  call/.style={<->, line width=0.4pt, densely dashed}]
  \node[txt] at (22.5, 17) {(a) Path Tracing};
  \draw[line width=0.4pt] (1, 1) rectangle (5.6, 4.6);
  \draw[line width=0.4pt] (5.6, 2.2) -- (7.6, 1.2) -- (7.6, 4.4) -- (5.6, 3.4) -- cycle;
  \node[txt, anchor=north] at (4.3, 0.6) {camera};
  \draw[line width=0.4pt, fill=white] (10.6, -5) rectangle (11.9, 9);
  \foreach \y in {-3.6, -2.2, ..., 8} { \draw[line width=0.3pt] (10.6, \y) -- (11.9, \y); }
  \node[txt, anchor=south] at (11.25, 9.3) {pixels};
  \draw[line width=0.4pt] (15, -12) -- (44.5, -12);
  \draw[obj] (38, -6) circle (4.6);
  \draw[obj] (25.5, 3.7) rectangle (29.5, 6.2);
  \fill (23, 11) circle (0.9);
  \foreach \a in {0, 45, ..., 315} { \draw[line width=0.4pt] ($(23, 11)+(\a:1.4)$) -- ($(23, 11)+(\a:2.4)$); }
  \node[txt, anchor=west] at (25.8, 11) {light};
  \draw[ray] (7.6, 3) -- (22, -12);
  \node[txt, anchor=north east] at (15, -6.5) {primary};
  \draw[shadow] (22, -12) -- (23, 9.6);
  \draw[ray] (22, -12) -- (33.69, -7.61);
  \node[txt, anchor=south] at (27.9, -8.1) {bounce};
  \draw[shadow] (33.69, -7.61) -- (27.19, 3.7);
  \node[txt, anchor=west] at (30.6, 1.6) {blocked};
  \node[txt, anchor=east, align=right] at (21.8, 1) {shadow\\rays};
  \draw[ray] (7.6, 4) -- (44.5, 10.3);
  \node[txt, anchor=north east] at (44.5, 9.4) {miss};
  \begin{scope}[xshift=47.5mm, xscale=0.97]
  \node[txt] at (19.5, 17) {(b) Acceleration Structures};
  \draw[frame, dashed] (0.5, 1.2) rectangle (38.5, 13.6);
  \node[tag] at (2, 13.6) {\acs{TLAS}};
  \node[node] (t0) at (24, 10.6) {};
  \node[node] (t1) at (17.6, 7) {};
  \node[node] (t2) at (30.4, 7) {};
  \foreach \x/\p [count=\i] in {14.6/t1, 20.6/t1, 27.4/t2, 33.4/t2} {
    \node[node, fill=black!6] (i\i) at (\x, 3.4) {};
    \draw[flow] (\p.south) -- (i\i.north);
  }
  \draw[flow] (t0.south) -- (t1.north);
  \draw[flow] (t0.south) -- (t2.north);
  \node[txt, anchor=west] at (1.5, 3.4) {instances};
  \foreach \x in {0.5, 20.25} {
    \draw[frame] (\x, -13.5) rectangle ++(18.25, 10.5);
    \node[tag] at (\x+1.2, -3) {\acs{BLAS}};
    \draw[line width=0.3pt, densely dashed] (\x+2.8, -12.6) rectangle ++(6.4, 6.4);
    \draw[line width=0.3pt, densely dashed] (\x+10, -12.6) rectangle ++(5.4, 6.4);
    \draw[tri] (\x+3.4, -12) -- ++(2.6, 0) -- ++(-1, 3.8) -- cycle;
    \draw[tri] (\x+5.9, -11.4) -- ++(2.7, 0.6) -- ++(-1.8, 3.6) -- cycle;
    \draw[tri] (\x+10.6, -11.8) -- ++(4.2, 0.8) -- ++(-2.6, 3.8) -- cycle;
  }
  \foreach \i/\x in {1/11.6, 2/17.6, 3/30.4, 4/36.4} { \draw[flow, ->] (i\i.south) -- (\x, -3); }
  \end{scope}
  \begin{scope}[xshift=1.5mm]
  \draw[frame] (88.5, -13.4) rectangle (102.5, 13.6);
  \node[tag] at (89.6, 13.6) {GPU};
  \foreach \x in {90, 96} { \foreach \y in {7.7, 3.9, 0.1} { \draw[frame, fill=white] (\x, \y) rectangle ++(5, 3); } }
  \draw[frame, fill=black!25] (96, 7.7) rectangle ++(5, 3);
  \node[blk, minimum width=12mm, minimum height=3mm] (gl2) at (95.5, -4.2) {L2};
  \node[blk, minimum width=12mm, minimum height=3mm] (gdram) at (95.5, -9.2) {DRAM};
  \draw[flow] (gl2.south) -- (gdram.north);
  \end{scope}
  \draw[line width=0.3pt, densely dashed] (102.5, 10.7) -- (105.6, 13.6);
  \draw[line width=0.3pt, densely dashed] (102.5, 7.7) -- (105.6, -13.4);
  \begin{scope}[xshift=105.6mm]
  \node[txt] at (27.1, 17) {(c) The GPU and One Trace Call};
  \draw[frame, dashed] (0, -13.4) rectangle (70, 13.6);
  \node[tag] at (1.6, 13.6) {\acs{TPC}};
  \draw[frame] (1.4, -12) rectangle (66.2, 9.8);
  \draw[frame, fill=white] (2.6, -10.8) rectangle (67.4, 11);
  \node[tag] at (4, 11) {\acs{SM}};
  \node[blk, minimum width=20.5mm, minimum height=4.6mm] (rg) at (14.35, 5.6) {ray generation};
  \node[blk, minimum width=20.5mm, minimum height=4.6mm] (ah) at (14.35, -1.0) {any-hit};
  \node[blk, minimum width=20.5mm, minimum height=4.6mm] (ch) at (14.35, -7.6) {closest-hit or miss};
  \node[blk, minimum width=15.4mm, minimum height=16mm] (tr) at (43.3, -1.0) {\acs{BVH}\\traversal};
  \node[tag] at (36.8, 7.0) {\acs{RT} core};
  \node[blk, minimum width=6.5mm, minimum height=7mm] (l1) at (62.65, -1.0) {L1};
  \draw[flow, ->] (rg.east) -- (rg.east -| tr.west);
  \node[txt, anchor=south] at (30.1, 7.0) {trace call};
  \draw[call] (ah.east) -- (ah.east -| tr.west);
  \draw[flow, ->] (ch.east -| tr.west) -- (ch.east);
  \draw[flow, <->] (tr.east) -- (l1.west);
  \node[txt, anchor=south] at (55.2, 0.3) {nodes};
  \node[rtnum] at (tr.north east) {1};
  \node[rtnum] at (70, 13.6) {2};
  \node[rtnum] at (55.2, -1.0) {3};
  \node[rtnum] at (30.1, 5.6) {4};
  \node[rtnum] at (30.1, -1.0) {5};
  \end{scope}
\end{tikzpicture}

%% file: tex/3_arcosim.tex
\section{\name{}}\label{sec:arcosim}

Like \vsim{}, \name{} is an execution-driven simulator built on GPGPU-Sim. It runs a Vulkan program through Mesa. A functional model executes the program's instructions, and a timing model simulates their cycles. \name{} changes both models. We refine its functional model to follow the Vulkan specification of ray tracing. In its timing model, we replace \vsim{}'s modeling assumptions about the \ac{RT} pipeline and the memory hierarchy with mechanisms that we identify on the GPU with microbenchmarks.

\subsection{Functional Model}\label{sec:arco_functional}

For each ray, the functional model traverses the acceleration structures and computes the result of the trace call. This result includes which nodes and triangles the ray hits, which candidates go to an any-hit shader and which hit the call returns. The timing model simulates the cycles of this work, so a functional difference also changes the cycles. The Vulkan specification defines part of this result, such as which triangles ray flags and instance masks let a ray hit and which candidates are opaque. \name{} follows the specification and also removes the other differences in Table~\ref{tab:functional}.

We check the functional model against the GPU with two test programs and one unmodified application. Both programs pass on an RTX GPU and on \name{}. The first runs \imageChecks{} checks of image and buffer accesses. The second traces rays with different flags and masks through acceleration structures that are built, copied and compacted in several ways, and checks what each ray hits. The application, NVIDIA's \texttt{vk\_mini\_samples} ray tracer~\cite{nvidiaVkMiniSamples}, renders on \name{} almost the same image as on the GPU. The two images differ by \vkminiDiff{} out of 255 per color value on average.

\subsection{\acs{RT} Pipeline Model}\label{sec:arco_rt}

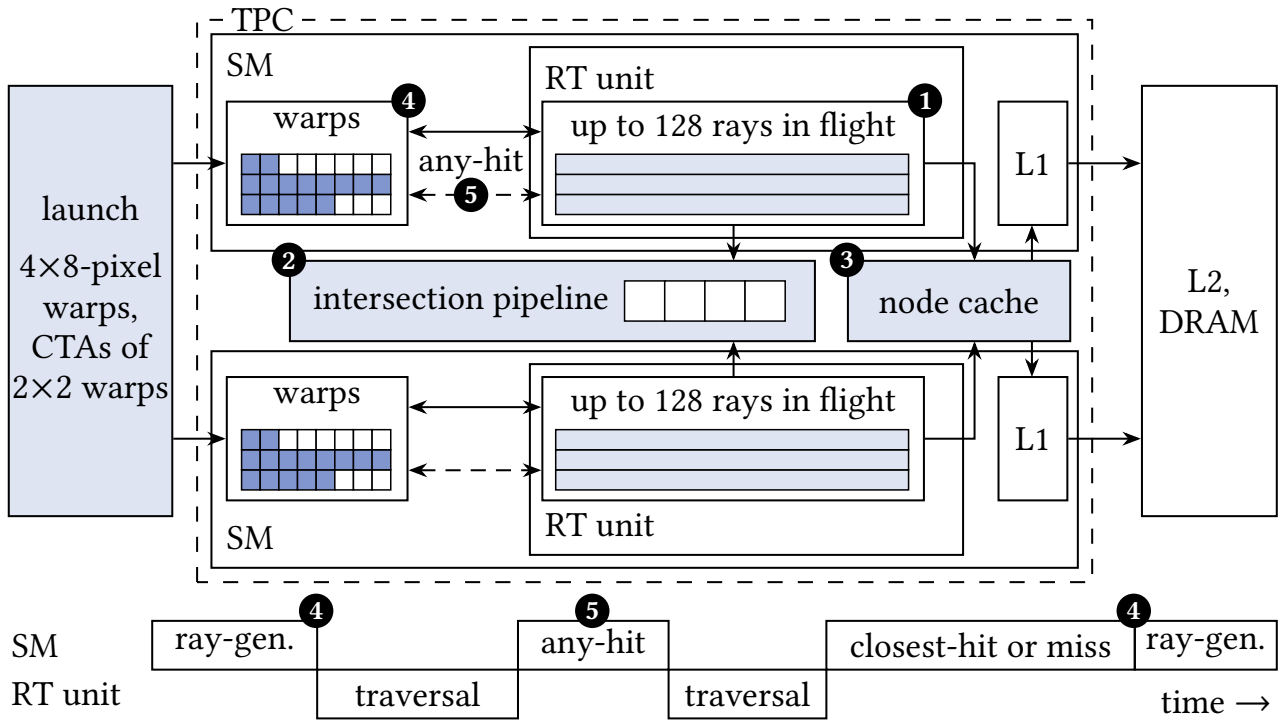
\begin{figure}[b]
\centering
\resizebox{\linewidth}{!}{\input{figures/fig_rtmodel}}
\Description{ }
\caption{The \acs{RT} pipeline of one \acs{TPC} as \name{} models it, with its mechanisms numbered. The blocks between the two \acsp{SM} serve both. The strip shows one trace call in time.}
\label{fig:rtmodel}
\end{figure}

Once the functional model traces as many rays as the GPU, the cycles of a frame depend on how the GPU's undocumented \ac{RT} pipeline processes these rays. We identify this pipeline on the GPU itself, one mechanism at a time, with microbenchmarks. These are small Vulkan programs that each vary one input, such as the rays that a warp traces or the number of \acp{SM} in use. We measure how long a trace call takes with the GPU's timers, and we use NVIDIA's profiler to see where the warps wait. For each of the five questions of Section~\ref{sec:bck_rthw}, we present what we learn about the GPU, the evidence for it and how \name{} models it. Fig.~\ref{fig:rtmodel} shows the resulting model of one \ac{TPC}, with each part numbered by its question. Table~\ref{tab:evidence} lists the cycles of each microbenchmark, and Table~\ref{tab:params} lists the parameters of \name{}'s mechanisms and whether we measured, fitted, inferred or assumed each one. For comparison, we also run the microbenchmarks with \vsim{}'s \ac{RT} unit.

\begin{table}[t]
\caption{Cycles of the microbenchmarks for mechanisms 1--5.}
\label{tab:evidence}
\centering\footnotesize\setlength{\tabcolsep}{2.5pt}
\begin{tabular}{@{}llrrr@{}}
\toprule
 & \textbf{Microbenchmark} & \textbf{GPU} & \textbf{\begin{tabular}[b]{@{}r@{}}\vsim{}'s\\\acs{RT} unit\end{tabular}} & \textbf{\name{}} \\
\midrule
\rtstep{1} & Trace call, 16 warps, 1 / 32 rays & \warpCardOneRay{} / \laneCostAll{} & \laneUfourOne{} / \laneUfourAll{} & \warpArcoOneRay{} / \laneArcoAll{} \\
\rtstep{2} & Trace call, 23 / 24 \acsp{SM} & \portCardA{} / \portCardB{} & \portUfourA{} / \portUfourB{} & \portArcoA{} / \portArcoB{} \\
\rtstep{3} & 1 / 64 triangles tested & \triCardOne{} / \triCardSixtyfour{} & \triUfourOne{} / \triUfourSixtyfour{} & \triArcoOne{} / \triArcoSixtyfour{} \\
\rtstep{4} & Empty trace call, unsplit / split & \cardTraceWhole{} / \cardTraceCont{} & \callUpCost{} / n/a & \arcoTraceWhole{} / \arcoTraceCut{} \\
\rtstep{5} & Any-hit candidate & \anyhitCardCost{} & \anyhitUpCost{} & \anyhitArcoCost{} \\
\bottomrule
\end{tabular}
\end{table}

\begin{figure}[t]
\centering
\includegraphics[width=\linewidth]{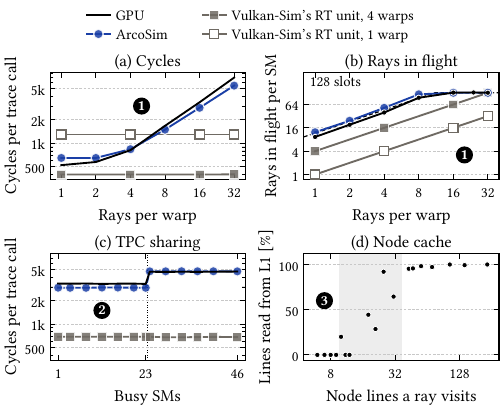}
\Description{ }
\caption{(a) Cycles of one warp's trace call and (b) rays in flight per \acs{SM}, with 16 warps on every \acs{SM}. The dashed line marks the GPU's limits of \warpsCardSM{} warps and \rtMaxRays{} rays. (c) Cycles of a trace call, one \acs{SM} per \acs{TPC} first. (d) Share of a ray's node lines that the GPU's L1 receives again in each call.}
\label{fig:lanes}
\end{figure}

\rtstep{1} The \ac{RT} core divides its capacity among rays, not among warps. This matters for path tracing, where the lanes of a warp end their paths at different bounces, so later trace calls carry fewer and fewer rays. We measure it with 1 to 32 lanes of a warp that trace identical rays. A warp alone on the GPU takes about the same time with one ray as with 32, so the \ac{RT} core traverses the rays of a warp in parallel. With 16 warps on every \ac{SM}, however, the cost grows with the rays of each warp, because the warps compete for the \ac{RT} core and a warp with more rays takes a larger share of it (Fig.~\ref{fig:lanes}a). \vsim{}'s \ac{RT} unit takes in whole warps, so its cost stays flat.

With 16 warps on an \ac{SM}, the \ac{RT} core holds about \rtMaxRays{} of their rays at a time, each in its own slot. We find the warps inside it with the profiler, which records in every cycle why each warp stalls. We count a warp as inside when it waits for a long-latency result that does not come through the L1. With 32 rays per warp, about \fullWarpsCardSM{} warps are inside, and with 16 rays about \halfWarpsCardSM{}, so the warps inside always carry about \rtMaxRays{} rays (Fig.~\ref{fig:lanes}b). To test whether a ray frees its slot before the rest of its warp finishes, we let half the rays of each warp stop before their first triangle. The \ac{RT} core then holds almost twice as many warps, so a ray that stops early does not hold a slot while the rest of its warp traverses the \ac{BVH}.

Warps with few rays, however, cannot fill the \ac{RT} core. It admits at most about \warpsCardSM{} warps of an \ac{SM}, so with one ray per warp, only about \warpsCardSM{} rays are in flight (Fig.~\ref{fig:lanes}b). Pan et al.~\cite{panRayByRay2026} report the same limit of \warpsCardSM{} warps on an RTX~5090. \name{}'s \ac{RT} unit has \rtMaxRays{} slots per \ac{SM} with any number of warps and frees a slot as soon as its ray finishes (Fig.~\ref{fig:rtmodel}).

\rtstep{2} Although each \ac{SM} has its own \ac{RT} core~\cite{nvidiaTuring2018}, the two \acp{SM} of a \ac{TPC} share a resource that limits their traversal. We measure this sharing with a traversal-bound microbenchmark that runs first on 23 \acp{SM}, one in each \ac{TPC}, and then on 24, where two of them share a \ac{TPC}. The 24th \ac{SM} raises the time of a trace call from \portCardA{} to \portCardB{} cycles on the GPU but leaves it unchanged on \vsim{}'s independent \ac{RT} units (Table~\ref{tab:evidence}). On the GPU, the time stays flat from 1 to 23 busy \acp{SM} and again from 24 to 46 (Fig.~\ref{fig:lanes}c), so the resource is shared within a \ac{TPC}, not across the GPU. \name{} models this resource as an intersection pipeline that both \acp{SM} share (Fig.~\ref{fig:rtmodel}). The pipeline performs their instance and triangle tests, at a cost per test that we fit to microbenchmarks. With it, the 24th \ac{SM} also slows \name{}'s trace calls (Table~\ref{tab:evidence}). Even rays that miss the whole scene take longer to enter the \ac{RT} core when more warps trace, so \name{} charges a fitted cost for each ray that enters the \ac{RT} unit and for each hit result that returns (Table~\ref{tab:params}).

\rtstep{3} Traversal also reads \ac{BVH} nodes, and a small cache for these nodes appears to serve both \acp{SM} of a \ac{TPC}. To find this cache, we let one ray traverse the same nodes in every trace call and grow how many it visits, as in a sweep for a cache's capacity. With \nodeCacheCardLines{} to \nodeCacheHeldMaxLines{} cache lines of \ac{BVH} nodes or fewer, none of the ray's reads reaches the L1, so we suspect that a cache in front of the L1 holds them. From \nodeCacheLostLines{} cache lines on, almost every read does (Fig.~\ref{fig:lanes}d). In between, the share varies irregularly with the number of cache lines, which suggests a replacement policy that we could not identify. \name{} assumes LRU (Table~\ref{tab:params}).

To find which \acp{SM} share it, we let two \acp{SM} loop over different nodes. Two \acp{SM} of one \ac{TPC} miss as often as one \ac{SM} that loops over both groups, whereas two \acp{SM} of different \acp{TPC} miss less often. Such sharing is cheap because traversal only reads the \ac{BVH}, so the cache needs no coherence between the two \acp{SM}. It can also help, because every ray starts at the same root and many rays visit the same upper nodes. The node cache sends its misses to the L1 of either \ac{SM}, chosen by address, about half to each. A node read that also misses the L1 fetches a whole 128-byte cache line from the L2. \name{} models one node cache per \ac{TPC}, which serves a node at the cost of an L1 hit and sends its misses along the same path as on the GPU (Fig.~\ref{fig:rtmodel}).

\begin{table}[t]
\caption{Parameters of \name{}'s timing mechanisms.}
\label{tab:params}
\centering\footnotesize\setlength{\tabcolsep}{2.5pt}
\begin{tabular}{@{}llll@{}}
\toprule
 & \textbf{Parameter} & \textbf{Value} & \textbf{Source} \\
\midrule
\rtstep{1} & Rays in flight per \acs{SM} & \rtMaxRays{} & measured \\
\rtstep{2} & \acsp{SM} sharing an intersection pipeline & \rtIssueSMs{} & inferred \\
 & Average cost per ray, per hit result & \rtCostRay{}, \rtCostHit{} cycles & fitted \\
 & Average cost per test (instance, triangle) & \rtCostInstance{}, \rtCostTriangle{} cycles & fitted \\
\rtstep{3} & Node cache per \acs{TPC} & \nodeCacheSectors{} sectors, LRU & assumed \\
 & \acs{BVH} nodes & 128 B, 12 children & measured \\
 & \acs{BVH} builder & Ylitie et al. & assumed \\
 & Triangle blocks & 128 B, GPU's format & measured \\
\rtstep{4} & Ray set-up, trace call latency & \rtRayLatency{}, \rtCallLatency{} cycles & fitted \\
 & Continuation latency & \rtContLatency{} cycles & fitted \\
\addlinespace
Memory & L1 sets $\times$ ways, lines & $256\times4$, \lOneLinesCard{} & measured \\
 & L2 return per slice & \ltwoReturnBytes{} B/cycle & fitted \\
 & DRAM row activations & every \dramActNs{} ns & fitted \\
\addlinespace
Launch & Ray-generation launch tile & $4\times8$ pixels & measured \\
 & Kernel launch latency & \rtLaunchLatency{} cycles & measured \\
\bottomrule
\end{tabular}
\end{table}

How many lines a ray fetches also depends on how the \ac{BVH} is laid out in memory. The GPU's driver builds a \ac{BVH} of 128-byte nodes (one cache line each). Each node holds the bounding boxes of up to twelve children at reduced precision and the references to these children. The driver packs the triangles of a leaf in 128-byte blocks. We decoded the format of these blocks, but not how a node encodes the boxes and the references. \name{} therefore packs the triangles in blocks of the GPU's format and builds its own nodes of the same size and with as many children, by the method of Ylitie et al.~\cite{ylitieEfficient2017}. Like the GPU, it fetches the triangles of a leaf together.

\rtstep{4} Even with an empty \ac{TLAS}, a trace call costs the GPU \cardTraceWhole{} cycles or more. A path tracer makes such a call for every ray of a path. On \vsim{}'s \ac{RT} unit, which models the call as one long instruction, the same call takes \callUpCost{} cycles (Table~\ref{tab:evidence}). The cost depends on how the driver compiles the shader around the call, in one of two forms. In the unsplit form, the GPU appears to suspend the calling shader and resume it when the call returns. In the split form, the driver splits the ray-generation shader at every trace call. Before the call, the shader saves to memory the values that it needs afterwards, and then ends. When the call returns, the GPU runs the code after the call, the continuation, as a separate shader that first reloads these values. We find our path tracer, \tracer{}, in split form in the driver's on-disk cache of compiled shaders. \name{} models both forms, with latencies that we fit to these microbenchmarks. We simulate every program of our evaluation in split form.

In split form, the GPU groups the lanes of a warp by the trace call at which they wait. We infer these groups from how often the GPU runs each part of the code, which we estimate from its instruction counters. Lanes that skip a trace call run on to their next one. Lanes that wait at the same trace call send their rays to the \ac{RT} core together. When these rays finish, the lanes run the call's continuation once, as one group. In this form, the GPU does not reconverge the lanes of a warp at the end of a branch or a loop. \name{} follows these rules (the shaded lanes in Fig.~\ref{fig:rtmodel} wait at a trace call). On our microbenchmarks, it then runs each part of the code about as often per trace call as the GPU does.

\rtstep{5} The \ac{RT} core appears to send each non-opaque candidate out to its any-hit shader on the \ac{SM} and back. With rays that cross non-opaque triangles whose any-hit shader rejects every candidate, each candidate costs the GPU \anyhitCardCost{} cycles, against \anyhitUpCost{} on \vsim{}'s \ac{RT} unit, which runs these shaders after the traversal ends (Table~\ref{tab:evidence}). \name{} also sends each non-opaque candidate out of the \ac{RT} unit to its any-hit shader and back, so the shader's result takes effect during the traversal (the dashed arrows in Fig.~\ref{fig:rtmodel}). An accepted candidate becomes the nearest hit at once, and the traversal then skips the boxes beyond it.

\subsection{Memory Hierarchy Model}\label{sec:arco_memory}

Node-cache misses share the L1 and the L2 with the shaders' loads and texel reads, so the cycles of a frame also depend on the caches and DRAM. We measure them with the methods of earlier studies that dissected the memory of NVIDIA GPUs~\cite{wongDemystifying2010,meiDissecting2017,jiaDissectingVolta2018}. We choose the addresses that each warp reads and use timers and the profiler's hit counters to find which reads miss. From the amount of data at which misses start and the order in which lines leave, we find the size, organization and replacement policy of each cache.

Each \ac{SM} has a \lOneBlockKB{}~KB block of on-chip memory, which is split between the L1 and shared memory. We measure that when the GPU runs a ray-tracing pipeline, the L1 takes \lOneDataKB{}~KB of this block, or \lOneLinesCard{} cache lines. Its tags, however, cover 256 sets of four ways, enough for the whole block to serve as L1. An XOR of address bits selects the set of a line. All sets share the \lOneLinesCard{} lines of data. Within a set, the L1 replaces lines by segmented LRU. The L1 writes local stores through to the L2. \name{} replaces \vsim{}'s fully associative LRU cache with a model of this L1.

When a warp's load misses several 32-byte sectors of a cache line, the GPU's L1 fetches them from the L2 with one request, whereas \vsim{} sends one request per sector. \name{}'s L2 slices return lines at a rate that we fit to microbenchmarks. The GPU spreads its reads over the DRAM channels and banks by hashing their addresses. Among GPGPU-Sim's address mappings, \name{} uses the one whose read rates come closest to the GPU's. Its GDDR6 model spaces the row activations of a channel by an interval that we fit to the GPU's read bandwidth. With this interval, \name{}'s read bandwidth differs from the GPU's by at most \dramFitErr{} for access patterns from random to sequential.

\subsection{\texorpdfstring{Beyond the \acs{RT} Core and Memory}{Beyond the RT Core and Memory}}\label{sec:arco_other}

Rays from neighboring pixels tend to visit the same \ac{BVH} nodes, so the way the GPU assigns pixels to warps and warps to \acp{SM} affects how often the caches hit. \name{} launches a ray-generation shader in the order that we measure on the GPU (the launch block in Fig.~\ref{fig:rtmodel}). A warp covers a tile of $4\times8$ pixels, and a \ac{CTA} covers $2\times2$ tiles. The \acp{CTA} go in Z order to the least-loaded \ac{SM}. With this order, each \ac{SM} receives as many \acp{CTA} as on the GPU on launches of up to $192\times192$ pixels.

\name{} includes further changes and features, which its open-source release will document. We extend Mesa's translation of shaders into \ac{PTX} with passes that bring the code closer to \ac{SASS}. \name{} fetches instructions through a model of the L1 instruction cache, with instructions as large as those of \ac{SASS}, and models the latency of resolving a branch. It reads texels through the L1 data cache and models uniform loads as constant-cache reads that always hit. It decodes BC1, BC3, BC4 and BC5 textures as an RTX GPU does and reads texels in NVIDIA's block-linear layout. For animated scenes, it uses Mesa's lavapipe to refit and compact the acceleration structures. Its \ac{RT} unit returns hit results in registers, as the GPU does, whereas \vsim{}'s \ac{RT} unit writes them to memory.

\name{} also fixes three issues in the timing model that it inherits. In that model, a launch of 1024 \acp{CTA} deadlocks. Its L1 maps every access below 4~GB to one bank. It also sends each write-back to the L2 slice of the miss that evicted the line, not to the line's own slice, so later reads of the line miss in the L2.

%% file: figures/fig_rtmodel.tex
\begin{tikzpicture}[x=1mm, y=1mm,
  font=\footnotesize, >={Stealth[length=1.3mm]},
  blk/.style={draw, line width=0.4pt, align=center, inner sep=0pt},
  new/.style={fill=arco!14},
  frame/.style={draw, line width=0.4pt},
  slot/.style={draw, line width=0.3pt, fill=arco!14},
  txt/.style={inner sep=0.6pt},
  flow/.style={<->, line width=0.4pt},
  call/.style={<->, line width=0.4pt, densely dashed}]
  \node[blk, new, minimum width=11.4mm, minimum height=30mm, anchor=west] (launch) at (0, 0)
    {launch\\[1.2mm]$4{\times}8$-pixel\\warps,\\\acsp{CTA} of\\$2{\times}2$ warps};
  \draw[frame, dashed] (13.2, -19.6) rectangle (75.6, 19.6);
  \node[txt, fill=white, anchor=west, inner xsep=1.5pt] at (15, 19.6) {\acs{TPC}};
  \node[blk, new, minimum width=36.6mm, minimum height=5.6mm, anchor=west] (ip) at (19.6, 0) {};
  \node[txt, anchor=west] at (21.0, 0) {intersection pipeline};
  \foreach \i in {0,...,3} { \draw[line width=0.3pt, fill=white] (43.0+\i*2.8, -1.4) rectangle ++(2.8, 2.8); }
  \node[blk, new, minimum width=15.5mm, minimum height=5.6mm, anchor=west] (nc) at (58.5, 0) {node cache};
  \foreach \s/\n in {1/a, -1/b} {
    \draw[frame] (14.2, \s*3.5) rectangle (74.6, \s*18.6);
    \node[txt, anchor=west] at (15, \s*16.5) {\acs{SM}};
    \draw[frame] (36.4, \s*4.4) rectangle (66.6, \s*17.7);
    \node[txt, anchor=west] at (37.2, \s*15.6) {\acs{RT} unit};
    \node[blk, minimum width=12.6mm, minimum height=8.6mm, anchor=west] (w\n) at (15.2, \s*9.6) {};
    \node[txt, anchor=north] at ($(w\n.north)+(0,-0.5mm)$) {warps};
    \foreach \r/\k in {0/5, 1/8, 2/2} {
      \foreach \i in {0,...,7} {
        \pgfmathparse{\i<\k ? "arco!55" : "white"}
        \edef\lanefill{\pgfmathresult}
        \draw[line width=0.3pt, fill=\lanefill] ($(w\n.south west)+(1.1mm+\i*1.3mm, 0.8mm+\r*1.4mm)$) rectangle ++(1.3mm, 1.4mm);
      }
    }
    \node[blk, minimum width=26.6mm, minimum height=8.6mm, anchor=west] (r\n) at (37.2, \s*9.6) {};
    \node[txt, anchor=north] at ($(r\n.north)+(0,-0.5mm)$) {up to \rtMaxRays{} rays in flight};
    \foreach \i in {0,...,2} { \draw[slot] ($(r\n.south west)+(1.0mm, 0.8mm+\i*1.4mm)$) rectangle ++(24.6mm, 1.4mm); }
    \node[blk, minimum width=4.8mm, minimum height=8.6mm, anchor=west] (l\n) at (69, \s*9.6) {L1};
    \draw[flow, ->] (launch.east |- w\n) -- (w\n);
    \draw[flow, ->] (r\n.east) -- (67.4, \s*9.6) -- (67.4, \s*2.8);
    \draw[flow, ->] (71.4, \s*2.8) -- (71.4, \s*5.3);
    \draw[flow, ->] (l\n.east) -- (79, \s*9.6);
    \draw[flow] ($(w\n.east)+(0, 2.2mm)$) -- ($(r\n.west)+(0, 2.2mm)$);
    \draw[flow, ->] (50.6, \s*5.3) -- (50.6, \s*2.8);
    \draw[call] ($(w\n.east)+(0,-2.2mm)$) -- ($(r\n.west)+(0,-2.2mm)$);
  }
  \node[txt] at (32.3, 9.6) {any-hit};
  \node[blk, minimum width=9.4mm, minimum height=30mm, anchor=west] (l2) at (79, 0) {L2,\\DRAM};
  \node[rtnum] at (ra.north east) {1};
  \node[rtnum] at (ip.north west) {2};
  \node[rtnum] at (nc.north west) {3};
  \node[rtnum] at (wa.north east) {4};
  \node[rtnum] at (32.3, 7.4) {5};
  \node[txt, anchor=west] at (0, -24.0) {\acs{SM}};
  \node[txt, anchor=west] at (0, -27.4) {\acs{RT} unit};
  \node[blk, minimum width=11.5mm, minimum height=3.4mm, anchor=west] at (10, -24.0) {ray-gen.};
  \node[blk, minimum width=14mm, minimum height=3.4mm, anchor=west] at (21.5, -27.4) {traversal};
  \node[blk, minimum width=10.5mm, minimum height=3.4mm, anchor=west] at (35.5, -24.0) {any-hit};
  \node[blk, minimum width=11mm, minimum height=3.4mm, anchor=west] at (46, -27.4) {traversal};
  \node[blk, minimum width=21.5mm, minimum height=3.4mm, anchor=west] at (57, -24.0) {closest-hit or miss};
  \node[blk, minimum width=9.9mm, minimum height=3.4mm, anchor=west] at (78.5, -24.0) {ray-gen.};
  \node[txt, anchor=east] at (88.4, -27.9) {time $\rightarrow$};
  \node[rtnum] at (21.5, -21.6) {4};
  \node[rtnum] at (78.5, -21.6) {4};
  \node[rtnum] at (40.75, -21.6) {5};
\end{tikzpicture}

%% file: tex/4_methodology.tex
\section{\texorpdfstring{Modeling and Calibrating with \acs{LLM} Agents}{Modeling and Calibrating with LLM Agents}}\label{sec:calibration}\label{sec:cal_agents}

Modeling and calibrating a simulator against real hardware is a painstaking process, especially in academia. Academic researchers do not have the chip's design, so finding the cause of each error takes many hypotheses and experiments. Recent \ac{LLM} agents can take on this work in loops that propose a change and test it. In FunSearch~\cite{romeraParedesFunSearch2023} and AlphaEvolve~\cite{novikovAlphaEvolve2025}, an \ac{LLM} proposes changes to a program, an evaluator scores each one, and the best programs seed the next proposals. In computer architecture, ArchAgent~\cite{guptaArchAgent2026} designs cache replacement policies in this way. Closest to our work, the concurrent CHIA~\cite{cuiCHIA2026} uses coding agents to make gem5's core match a RISC-V core's RTL.

In these loops, the evaluator is exact. It is a function of the program, a simulator or an RTL model. Our reference, in contrast, is a commercial GPU. We observe it only through timers and profiler counters, whose measurements are noisy. The evaluator also deserves special care, because agents optimize whatever it rewards. ArchAgent's authors report an agent that exploited a loophole in its simulator, and CHIA's authors report a parameter that an agent tuned to a single benchmark. CHIA reduces this risk with a benchmark suite that it withholds from its agents. We follow the same principle and test each change on private workloads. To our knowledge, ours is the first published work in which agents help model and calibrate an architecture simulator against commercial silicon. These agents are improving quickly. We present our loop as a case study of what they can already do for a simulator, in the hope that it helps our community understand their capabilities and benefit from similar methodologies.

\subsection{The Architect's Role}\label{sec:cal_architect}

An agentic loop has two parts, the agents and the \emph{harness}. The agents propose \emph{candidates}, new versions of the simulator's code. Our agents run Anthropic's Claude Fable 5.2 and Claude Opus 5.5, at high and xhigh effort. The harness is the deterministic code that sets the flow of each iteration, which Fig.~\ref{fig:loop} shows for one of the phases that we describe next. In our case, it gives an agent the model's current errors and the results of earlier iterations, runs the candidate that the agent proposes and compares its result with the GPU. Before the loop starts, we encode the problem in this harness. In its code, we set which information the agents see and which we withhold from them, how we measure the GPU, which quantities we compare and which statistical test we use to accept or reject a candidate. A flaw in the harness can thus lead us to accept wrong candidates, such as those that exploit a loophole in the evaluator. FunSearch and AlphaEvolve leave the same part to their users, who must supply the function that evaluates each program.

We used these agentic loops in three phases, each with its own goal and its own test for a candidate. We measure what each phase gained in Section~\ref{sec:eval_ablation}.

\subsection{Speeding Up the Simulator}\label{sec:cal_speed}

We first apply this agentic methodology to the software of the simulator, because simulation usually takes most of the time in each iteration of an agentic loop~\cite{krishnanArchGym2023,guptaArchAgent2026,cuiCHIA2026}. We start from upstream \vsim{}. The harness runs each candidate on our private workloads. To pass, a candidate must produce exactly the same output as the simulator before it, including the rendered image, the cycles and all the counters. It must also make a simulation faster, reduce its peak memory, or both. A lower simulation latency lets the loop iterate faster and potentially improve the model sooner, and it shortens the time to insight for architects. A smaller peak memory raises the throughput, because more simulations can run in parallel on the same server.

\subsection{\texorpdfstring{Refining the Functional Model}{Refining the Functional Model}}\label{sec:cal_functional}

We then use a second agentic loop on the functional model. Before starting the loop, we wrote a first version of \tracer{}, with basic glTF support and a software organization of our choice, as a base for the agents. The agents then have two tasks. First, they make the ray traversal of \name{} match the GPU and the Vulkan specification. Second, they add the features that our glTF scenes need, both in \tracer{} and in the simulator. For example, \name{} supports block-compressed textures. To save memory, games compress each block of $4\times4$ texels of a texture to 8 or 16 bytes, and the GPU decodes a block when a shader reads it. \tracer{} also runs any-hit shaders, which let rays pass through the transparent parts of leaves and fences. The harness tests each candidate in three ways. It runs our tests of the Vulkan specification, renders an image with \texttt{vk\_mini\_samples} and counts the rays that \name{} traces on our private workloads. A candidate passes if the tests still succeed and the image and the ray count stay at least as close to the GPU's as before.

\subsection{\texorpdfstring{Improving the Timing Model}{Improving the Timing Model}}\label{sec:cal_timing}\label{sec:cal_micro}\label{sec:cal_gate}

Finally, a third agentic loop improves the timing model, both its mechanisms and its parameters. The main difficulty in this phase is that errors can cancel. Papers on simulators sometimes report only the error in cycles, or how this error evolves. The cycles alone, however, are enough neither to report accuracy nor to guide a loop. Cancellation can mislead a test on cycles in two opposite ways. The first is a false positive. A candidate models a mechanism wrongly but, by accident or not, removes cycles where the model had an overhead elsewhere. The cycles move closer to those of the GPU, so a test on cycles alone would accept the candidate. The model would then hold two wrong mechanisms whose errors cancel. The second is a false negative. A candidate models a mechanism more like the GPU, but this exposes an error that the old behavior hid. Suppose, for example, that the model charged too little for each intersection test and too much for some other mechanism. A candidate that corrects the intersection test adds cycles, so the total moves away from the GPU. A test on cycles alone would reject this correct candidate.

To reduce both risks, we compare the model with the GPU on many metrics besides the cycles, such as the rays traced, the memory accesses and the cache hits. We measure these metrics on our microbenchmarks. Agents can quickly write new microbenchmarks and variations of them. They added \numMicroCasesAgents{} of our \numMicroCases{} microbenchmarks during the loop. We also measure on private workloads that we withhold from the agents, so that they cannot fit the model to them. These workloads are randomly generated programs, variants of the public scenes and the microbenchmarks at other settings. Last, we analyze each accepted candidate asynchronously. We check the plausibility of its mechanism and verify its measurements. If it does not hold up, we roll it back.

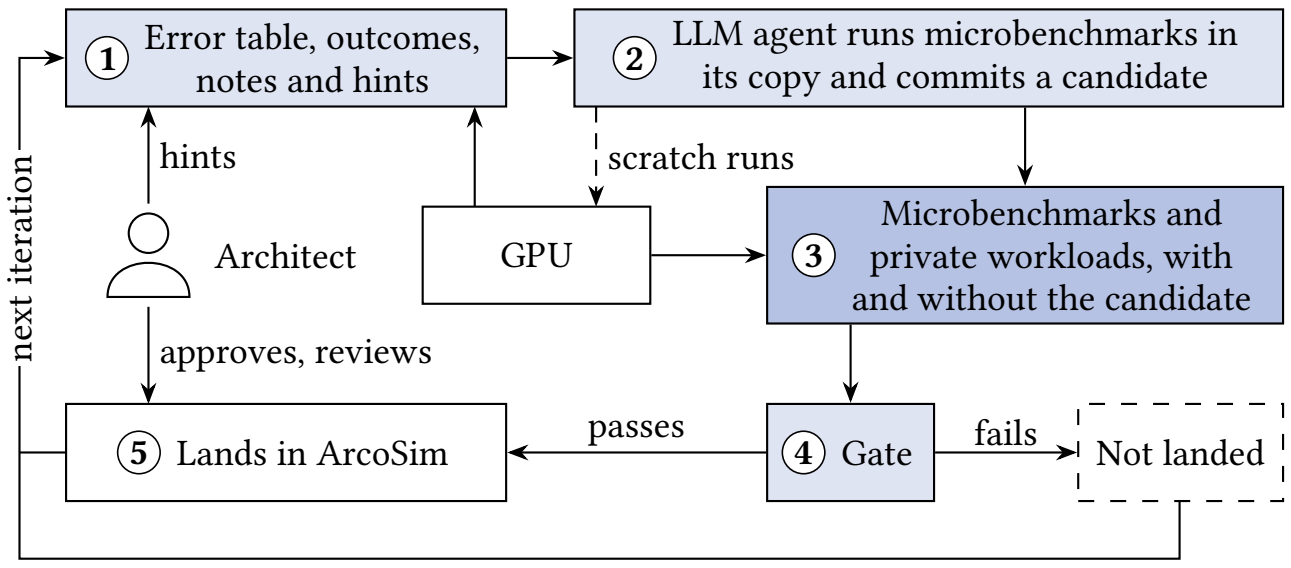
\begin{figure}[t]
\centering
\resizebox{\linewidth}{!}{\input{figures/fig_loop}}
\Description{ }
\caption{One iteration of the timing loop.}
\label{fig:loop}
\end{figure}

Fig.~\ref{fig:loop} shows one iteration of this phase. \loopstep{1}~The harness gives an agent the errors of the current model on the microbenchmarks, with the outcomes and notes of earlier iterations. \loopstep{2}~In its own copy of the simulator, the agent studies an error, runs experiments and commits a candidate. It also states which error the candidate fixes and which mechanism of the GPU it models. \loopstep{3}~The harness then runs the current model and the candidate on the microbenchmarks and on the private workloads. \loopstep{4}~An acceptance test, which we call the \emph{gate}, compares both models with the GPU. \loopstep{5}~A candidate that passes enters \name{} as the base of the next iteration.

Against false positives, the gate is strict. A candidate passes only if none of the compared metrics moves away from the GPU on the private workloads. At least one must also move closer, by more than the measurement noise.

A strict gate, however, makes false negatives more likely. The model can sit at a local optimum, where errors in two mechanisms cancel. In the earlier example, the gate rejects the candidate that corrects the intersection test, because it adds cycles. Only a second candidate, which lowers the cost of the other mechanism, brings the cycles back. Neither candidate passes the gate alone, so a loop that accepts one candidate at a time stays at the old optimum. Therefore, we keep the first candidate as the start of a \emph{chain}, as long as it brings the microbenchmarks of its own mechanism closer to the GPU. Each later candidate builds on the chain and must do the same for its own mechanism. Only the complete chain has to pass the gate. We then accept all its candidates as one, or we abandon the chain. The gate is never lowered, but the agents get several steps to reach it. Candidates that pass, alone or as a chain, enter \name{} at once.

In our experience, the loop sometimes stalls for a couple of days. We notice these stalls through a separate agent that monitors the loop and summarizes its experiments every day or every few hours. When the agents are stuck, we add a hint to the next iterations, such as an experiment to try. This phase took \calibWeeks{} weeks and brought \name{} to an average error of \mapeGltfA{}.%

%% file: figures/fig_loop.tex
\begin{tikzpicture}[x=1mm, y=1mm,
  font=\footnotesize, >={Stealth[length=1.4mm]},
  blk/.style={draw, line width=0.4pt, align=center, inner sep=0pt},
  new/.style={fill=arco!14},
  txt/.style={inner sep=0.8pt},
  flow/.style={->, line width=0.4pt},
  side/.style={->, line width=0.4pt, densely dashed}]
  \newcommand{\loopbox}[7]{%
    \node[blk, minimum width=#5, minimum height=6.4mm, #6, anchor=west] (#1) at (#3, #4) {};
    \node[txt, align=center] (#1t) at ($(#1.center)+(1.75mm,0)$) {#7};
    \node[loopnum, anchor=east] at ($(#1t.west)+(-0.7mm,0)$) {#2};
  }
  \loopbox{s1}{1}{4.5}{0}{29mm}{new}{Error table, outcomes,\\notes and hints}
  \loopbox{s2}{2}{38}{0}{46.7mm}{new}{\acs{LLM} agent runs microbenchmarks in\\its copy and commits a candidate}
  \loopbox{s3}{3}{50.7}{-13}{34mm}{fill=arco!32, minimum height=9mm}{Microbenchmarks and\\private workloads, with\\and without the candidate}
  \loopbox{s4}{4}{50.7}{-26}{11mm}{new}{Gate}
  \loopbox{s5}{5}{4.5}{-26}{29mm}{}{Lands in \name{}}
  \node[blk, dashed, minimum width=13.5mm, minimum height=6.4mm, anchor=west] (drop) at (71.2, -26) {Not landed};
  \draw[line width=0.4pt, fill=white] (10, -11.55) circle (1.3);
  \draw[line width=0.4pt, fill=white] (7.3, -15.75) .. controls (7.3, -12.75) and (12.7, -12.75) .. (12.7, -15.75) -- cycle;
  \node[txt, anchor=west] at (14, -13) {Architect};
  \node[blk, minimum width=15mm, minimum height=6.4mm, anchor=west] (gpu) at (28, -13) {GPU};
  \draw[flow] (s1) -- (s2);
  \draw[flow] (s2.south -| s3) -- (s3);
  \draw[flow] (s3.south -| s4) -- (s4);
  \draw[flow] (s4) -- node[txt, above=0.1mm] {passes} (s5);
  \draw[flow] (s4) -- node[txt, above=0.1mm] {fails} (drop);
  \draw[line width=0.4pt] (s5.west) -- (1.5, -26);
  \draw[flow] (77.95, -29.2) -- (77.95, -33) -- (1.5, -33) -- node[txt, fill=white, rotate=90, pos=0.6] {next iteration} (1.5, 0) -- (s1.west);
  \draw[flow] (10, -9.6) -- node[txt, right=0.4mm] {hints} (10, -3.2);
  \draw[flow] (10, -16.4) -- node[txt, right=0.4mm] {approves, reviews} (10, -22.8);
  \draw[flow] (31.5, -9.8) -- (31.5, -3.2);
  \draw[flow] (gpu) -- (s3);
  \draw[side] (39.5, -3.2) -- node[txt, right=0.4mm] {scratch runs} (39.5, -9.8);
\end{tikzpicture}%

%% file: tex/5_setup.tex
\section{Experimental Setup}\label{sec:methodology}\label{sec:cal_measure}

\subsection{GPU and Simulators}\label{sec:setup_gpu}

Our reference is the \card{} (GA104, \numSMs{} \acp{SM}, two per \ac{TPC}). To make our measurements repeatable, we lock its \ac{SM} clock at \clockSM{}~MHz and its memory clock at \clockMem{}~MHz and turn off PCIe power saving (ASPM). We time the ray-tracing dispatch of a frame with the GPU's timestamps, convert the time to \ac{SM} cycles and average it over three runs of the program. We observed that the cycles of a microbenchmark can change with where the driver places the program's data in GPU memory. Therefore, we measure each microbenchmark over several runs of the program and several placements~\cite{mytkowiczProducing2009,kaliberaRigorous2013}.

We run \vsim{} and its version of Mesa without changes to their released code, with the public specifications of this GPU~\cite{nvidiaAmpere2020,nvidiaLaptops30,nvidiaCudaGuide2026}. Table~\ref{tab:configs} gives the parameters of the GPU and of both simulators.

\input{tables/tab_arch}

\subsection{Workloads}\label{sec:arco_workloads}\label{sec:setup_workloads}

Our workloads come from two path tracers. LumiBench's own program scatters rays on simple materials, such as diffuse, metal and glass. A path gathers light only when it hits a light source, so the program traces no shadow rays. \tracer{} adds the features of a modern path tracer. It renders the materials of glTF with block-compressed textures at several resolutions, traces shadow rays toward the lights and runs any-hit shaders on alpha-tested geometry. It also shares one \ac{BLAS} among the instances of an object and plays skinned animations.

\begin{figure}[t]
\centering
\includegraphics[width=\linewidth]{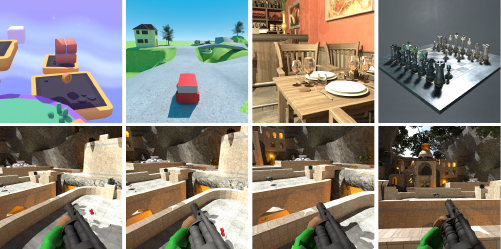}
\Description{ }
\caption{Examples of frames that \tracer{} renders. Top row, Starter Kit 3D Platformer~\cite{kenneyStarterKitPlatformer}, Truck Town~\cite{godotTruckTownDemo}, Bistro~\cite{orcaBistro2017} and ABeautifulGame~\cite{khronosSampleModels}, and bottom row, EternalValleyFPS from TauBench~\cite{alankoTauBench2022} as the camera moves.}
\label{fig:frames}
\end{figure}

For \tracer{}, we assembled a pool of \numScenes{} glTF scenes (Table~\ref{tab:scenes} and Fig.~\ref{fig:frames}). They come from the Khronos sample collection~\cite{khronosSampleModels}, TauBench~\cite{alankoTauBench2022}, NVIDIA's ORCA~\cite{orcaBistro2017,orcaSunTemple2017,orcaEmeraldSquare2017,orcaZeroDay2019}, games and demos built with the Godot engine~\cite{godotEngine}, and LumiBench, whose suite and demo scenes we exported to glTF. For the Godot scenes, a tool that we wrote plays each game with scripted input and exports its frames to one animated glTF file.

\begin{figure*}[t]
\centering
\includegraphics[width=\linewidth]{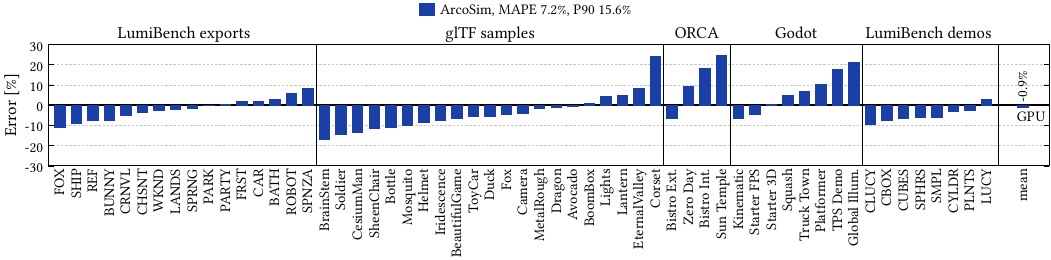}
\Description{ }
\caption{Signed error of \name{}'s frame cycles with \tracer{} on the glTF scenes at $256\times256$. The line at 0 is the GPU, whose standard error is at most \cardSeMax{} of its cycles.}
\label{fig:gltf}
\end{figure*}

%% file: tables/tab_arch.tex
\begin{table}[t]
\caption{GPU and simulator parameters, and the scene pool.}
\label{tab:configs}\label{tab:scenes}
\centering\footnotesize\setlength{\tabcolsep}{2pt}
\begin{tabular*}{\linewidth}{@{\extracolsep{\fill}}lrrr@{}}
\toprule
\textbf{Parameter} & \textbf{GPU} & \textbf{\name{}} & \textbf{\cfgUP{}} \\
\midrule
Instr.\ cache & -- & 128 KB & perfect \\
L1 size & 128 KB (88 data) & 128 KB (88 data) & 64 KB \\
L1 latency & 33 & 32 & 24 \\
L2 slices / ways & -- & 32 / 16 & 32 / 16 \\
L2 latency & 228 & 227 & 192 \\
DRAM latency & 396 & 399 & 301 \\
GDDR6 bus [bit] / rate [Gbps] & 256 / 14 & 256 / 14 & 256 / 14 \\
\acs{SM} / L2 clock [MHz] & 915 / 870 & 915 / 855 & 915 / 915 \\
Warps per \acs{SM} & 48 & 48 & 48 \\
\bottomrule
\end{tabular*}\par\vspace{6pt}
\setlength{\tabcolsep}{4pt}
\begin{tabular*}{\linewidth}{@{\extracolsep{\fill}}lrrrrr@{}}
\toprule
 & \multicolumn{3}{c}{\textbf{Scenes}} & & \\
\cmidrule(lr){2-4}
\textbf{Source} & \textbf{All} & \textbf{Animated} & \textbf{Any-hit} & \textbf{Instances} & \textbf{Size [MB]} \\
\midrule
glTF samples & 21 & 4 & 3 & 1--49532 & 0.11--856 \\
ORCA & 5 & 5 & 5 & 1056--7159 & 300--889 \\
Godot & 8 & 8 & 3 & 4--3083 & 0.34--368 \\
LumiBench & 16 & 0 & 0 & 5--549 & 0.38--704 \\
LumiBench demos & 8 & 0 & 0 & 2--4081 & 0.0022--73 \\
\bottomrule
\end{tabular*}
\end{table}

%% file: tex/6_evaluation.tex
\section{Evaluation}\label{sec:evaluation}

This section evaluates the accuracy of \name{} against the GPU and \vsim{}, and what each phase of Section~\ref{sec:cal_agents} gained.

\begin{figure}[t]
\centering
\includegraphics[width=\linewidth]{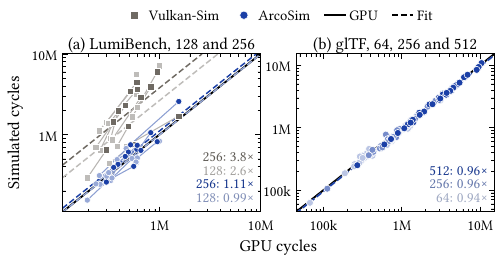}\\[2pt]
\includegraphics[width=\linewidth]{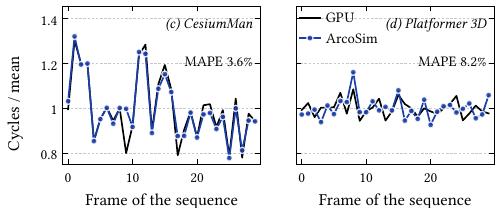}
\Description{ }
\caption{(a, b) Simulated against GPU frame cycles, darker at a higher resolution. A dashed line fits each resolution. (c, d) Cycles per frame, divided by the sequence's mean.}
\vspace{-0.5cm}
\label{fig:drift}
\end{figure}

\subsection{Functional Accuracy}\label{sec:eval_private}

We compare the number of rays that each simulator traces with the GPU's. On LumiBench's \numLumiProg{} scenes at $128\times128$, \vsim{}'s count differs from the GPU's by \raysLbnUP{} on average and by up to \raysLbnMaxUP{}. The functional loop of Section~\ref{sec:cal_functional} nearly closes this gap. \name{}'s count differs by \raysLbnFinal{} on average and by at most \raysLbnMaxFinal{} (Fig.~\ref{fig:phases}b). The timing results that follow thus compare \name{} and the GPU on nearly the same work.

\subsection{\texorpdfstring{Comparison with \vsim{}}{Comparison with Vulkan-Sim}}\label{sec:eval_lumibench}

LumiBench's own program is the only one of our workloads that \vsim{} runs. On this program, \name{} is closer to the GPU than \vsim{} on all \numLumiProg{} scenes at $128\times128$. Over these scenes, \name{}'s \ac{MAPE} is \mapeLumiProgA{} and its 90th-percentile error is \ptileLumiProgA{}, compared to \mapeLumiProgUP{} and \ptileLumiProgUP{} for \cfgUP{}. \cfgUP{} predicts more cycles than the GPU on every scene.

\subsection{Accuracy on glTF Scenes}\label{sec:eval_gltf}

Across the \numGltf{} glTF scenes at $256\times256$, \name{} has a \ac{MAPE} of \mapeGltfA{} and a 90th-percentile error of \ptileGltfA{} (Fig.~\ref{fig:gltf}). Its error is lowest on the LumiBench exports and demos and highest on the \numGltfOrca{} ORCA scenes. Its largest error is on \worstScene{}, at \worstSceneErr{} the GPU's cycles.

These scenes guided the calibration, because we used them to find errors and choose fixes. The held-out frames at $512\times512$ test the model on frames that did not. On these \numGltfTest{} frames, \name{} has a \ac{MAPE} of \mapeGltfTestA{}, compared to \mapeGltfTestScenesA{} on the same scenes at $256\times256$.

\subsection{Sensitivity to Resolution}\label{sec:eval_resolution}

Because simulation is slow, studies tend to simulate small frames, such as the $128\times128$ frames that LumiBench's authors use. A conclusion drawn at one resolution holds at another only if the simulator's error stays the same. \vsim{}'s error grows with the resolution. On the \numLumiDrift{} LumiBench scenes that it runs at both $128\times128$ and $256\times256$, its \ac{MAPE} almost doubles, to \mapeLumiDriftUPHi{} (Fig.~\ref{fig:drift}a, where a line joins the two resolutions of each scene).

With \tracer{}, \name{}'s \ac{MAPE} is \mapeGltfLoA{} at $64\times64$, \mapeGltfA{} at $256\times256$ and \mapeGltfTestA{} on the held-out frames at $512\times512$ (Fig.~\ref{fig:drift}b). Its error thus does not grow with the resolution, and a study on \name{} can choose the resolution by its simulation time.

\begin{figure}[t]
\centering
\includegraphics[width=\linewidth]{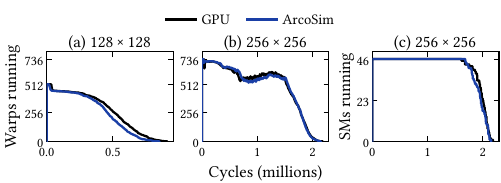}
\Description{ }
\caption{One frame of a LumiBench scene over time. (a, b) Warps running at $128\times128$ and at $256\times256$. (c) \acsp{SM} that still run a warp at $256\times256$.}
\label{fig:inframe}
\vspace{-0.5cm}
\end{figure}

The resolution also changes how a frame runs. A $128\times128$ frame has fewer warps than the GPU can run at once, so they all run in one wave (Fig.~\ref{fig:inframe}a). A $256\times256$ frame runs in waves, as the GPU starts a new warp each time one ends (Fig.~\ref{fig:inframe}b). Therefore, a study at $128\times128$ can misjudge a technique that schedules warps or balances the load of the \acp{SM}. \name{} follows the GPU in both cases, and its \acp{SM} finish when the GPU's do (Fig.~\ref{fig:inframe}c).

\subsection{Multi-Frame Accuracy}\label{sec:eval_multiframe}

Over a sequence, \name{}'s error is mostly a constant bias per application. On \mfScenes{} animated applications over \mfFrames{} frames, \name{}'s \ac{MAPE} is \mfMapeA{}. This error has two parts. On average, \name{}'s cycles are \mfUnderLo{} to \mfUnderHi{} below the GPU's, depending on the application. Around this bias, the error of a frame has a standard deviation of \mfErrSdLo{} to \mfErrSdHi{}. Figs.~\ref{fig:drift}c and~\ref{fig:drift}d show two of these applications. In CesiumMan, the GPU's cycles change from frame to frame by up to \frameVariation{}, and \name{} follows these changes. At $256\times256$, its \ac{MAPE} for CesiumMan's \numAnimFrames{} frames is \mapeAnimA{}. In the other animated applications, the GPU's cycles have a standard deviation of only \mfGpuCvRestLo{} to \mfGpuCvRestHi{} over the frames. Changes this small are within the spread of \name{}'s error.

\subsection{Model Evolution}\label{sec:eval_ablation}\label{sec:eval_ai}\label{sec:eval_perf}

\begin{figure}[t]
\centering
\includegraphics[width=\linewidth]{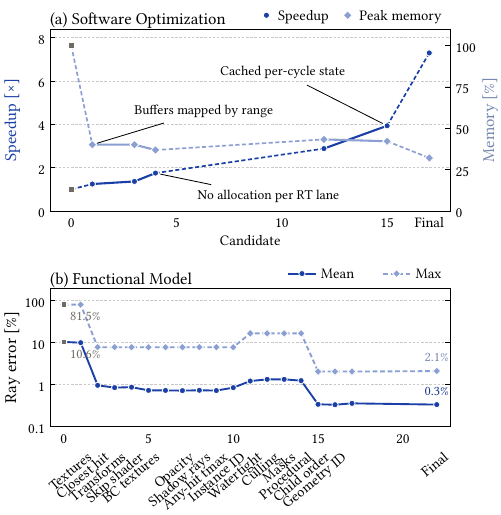}
\Description{ }
\caption{\name{} through the candidates of the first two phases of Section~\ref{sec:cal_agents}, in commit order. Candidate 0 is \vsim{}. (a) Speedup and peak memory on one LumiBench scene. (b) Ray error after each functional fix.}
\vspace{-0.01cm}
\label{fig:phases}
\end{figure}

\begin{figure}[t]
\centering
\includegraphics[width=\linewidth]{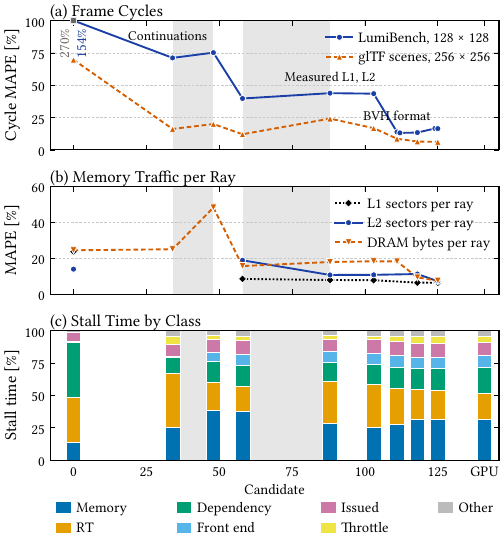}
\Description{ }
\caption{\name{}'s timing model at the versions that we measured, by the number of candidates evaluated up to each. Candidate 0 is \vsim{}. (a) Error in frame cycles. (b) Error in memory traffic per ray. (c) Stall time by class.}
\vspace{-0.5cm}
\label{fig:timing}
\end{figure}

Figs.~\ref{fig:phases} and~\ref{fig:timing} follow \name{} through its commit history in the three phases of Section~\ref{sec:cal_agents}. Agents wrote these commits under our supervision. Each commit that we evaluated is one candidate.

In the software optimization phase, the time to simulate a frame of one LumiBench scene fell by \speedChainTime{} and the peak memory by \speedChainMem{} (Fig.~\ref{fig:phases}a). The speed changes, drawn as solid steps, left the rendered image, the cycles and the instructions exactly as they were. The largest of them map each Vulkan buffer by its address range instead of one entry per 16 bytes, remove a heap allocation for each RT lane of every instruction, and cache state that the simulator read again in every cycle. The other steps also changed the model. The last step is faster because the final model simulates a third as many cycles.

Over \numSpeedScenes{} LumiBench scenes, \name{} simulates a frame \speedupUP{} faster than \cfgUP{} (geometric mean, \speedupUPMin{} to \speedupUPMax{}) and needs \memUP{} less memory (\memUPMin{} to \memUPMax{}). Each time is the median of three runs on one core of an \perfHostCpu{}.

In the functional model phase, \numFuncFixes{} fixes brought the rays that \name{} traces close to the GPU's count (Fig.~\ref{fig:phases}b). Some fixes remove a difference from the GPU that Table~\ref{tab:functional} lists, such as watertight traversal and the nearest-child order. Others add features that a modern path tracer and our glTF scenes use, such as block-compressed textures, the instance and geometry indices that hit shaders read, and shadow rays that end at their first accepted hit and skip the closest-hit shader. A correct fix can raise the error of a scene until a later fix lands, as fixes 11 and 15 show.

In Fig.~\ref{fig:timing}, each point is a version of the model that we measured along its history, at the number of candidates evaluated up to it. In the timing model phase, the \ac{MAPE} of frame cycles falls on LumiBench's own program and on the glTF scenes (Fig.~\ref{fig:timing}a). On LumiBench's program, the largest drop came with the version that changed the format of the \ac{BVH} and the memory path of the \ac{RT} unit, from \mapeLumiProgBeforeBvh{} to \mapeLumiProgAfterBvh{}. The versions after it lowered the error on the glTF scenes further but raised it on LumiBench's program to \mapeLumiProgA{}. We plan to continue the calibration to improve the model further. The \ac{MAPE} rises at some versions because errors in different parts of the model can cancel (Section~\ref{sec:cal_timing}). The gray bands mark the versions where the error in frame cycles rises while a statistic beneath the cycles moves toward the GPU.

By the final model, the statistics beneath the cycles are also close to the GPU. We compare them with the GPU's performance counters. Some versions do not report every statistic. The error of the L2 sectors per ray falls from \ltwoRayErrVsim{} at the start to \ltwoRayErrFinal{} (Fig.~\ref{fig:timing}b). The error of the DRAM bytes per ray falls from \dramRayErrVsim{} to \dramRayErrFinal{}.

We also split the stall time of SMs into classes, such as waiting for memory, for the \ac{RT} unit or for a dependency (Fig.~\ref{fig:timing}c). At the start, the \ac{RT} unit and dependencies take too large a share of the stall time, and memory and the front end too small a share. On \numStallScenes{} glTF scenes at $256\times256$, the starting model puts \stallWrongVsim{} of its stall time in the wrong class, compared to \stallWrongFinal{} for the final model.

From the start of the timing model phase to the final model, the agents committed \numCandidates{} candidates. Of these, we kept \numCandKept{} in the model and dropped the other \numCandDropped{}. Agents also ran the diagnoses that led to them. The calibration took \calibWeeks{} weeks, and agents worked during \costActiveWeeks{} of them. Their requests would cost at least \$\costLlmK{}k at API list prices, and the calibration ran at least \costSertJobsK{}k jobs on a shared cluster.

Agents also diagnosed three errors that showed only on whole scenes, in the path of L1 write-backs to the L2, in the handling of any-hit shaders and in the order of intersection tests.

\subsection{Limitations}\label{sec:eval_limits}

We validated \name{} on one GPU, an Ampere laptop GPU at locked clocks. Later NVIDIA GPUs add \ac{RT} hardware features that \name{} does not model, such as shader execution reordering and opacity micromaps~\cite{nvidiaAda2022}. Our calibration needs only Vulkan programs, GPU timestamps and profiler counters, but we have not repeated it on another GPU. We have not isolated why \vsim{}'s authors found an error of opposite sign on another GPU and configuration~\cite{saedVulkanSim2022}. \name{} does not model power.

\name{} builds its own \ac{BVH} nodes, because we could not decode how the GPU's driver encodes them. Therefore, the nodes that a ray visits and the tests that it runs may differ from the GPU's.

The private workloads are reused across candidates, and a validation set that is reused for many adaptive choices can yield false discoveries~\cite{dworkReusable2015}. New scenes would give a stronger test.

All our workloads are path-traced, with \sceneSpp{} samples per pixel and up to \sceneBounces{} bounces. Games trace fewer, more coherent rays (shadows, reflections, one bounce of global illumination) after rasterizing the frame. Our validation does not cover such ray mixes.

We validated all scenes at up to $256\times256$ pixels and \numGltfTest{} of them at $512\times512$. At $256\times256$, a frame of the slowest scene already takes about \slowSceneHours{} hours to simulate. Therefore, a multi-frame study trades scene size for sequence length.

%% file: tex/7_related_work.tex
\section{Related Work}\label{sec:related_work}

Prior work validates CPU simulators against real hardware. Black and Shen~\cite{blackCalibration1998} argued that performance models need systematic validation. Later work compares gem5~\cite{binkertGem52011} with ARM and x86 hardware and identifies the sources of its error~\cite{butkoAccuracy2012,gutierrezSources2014,walkerHardwareValidated2018,akramValidation2019}. ZSim~\cite{sanchezZSim2013} and Sniper~\cite{carlsonSniper2011} report validations against real systems. Nowatzki et al.~\cite{nowatzkiArchitectural2015} warn against validation at design points that are irrelevant to the study. Desikan et al.~\cite{desikanMeasuring2001} validated a simulator of an Alpha~21264 with microbenchmarks and found that some conclusions change on a validated simulator. \name{} applies the same practice to a GPU's \ac{RT} pipeline.

For GPUs, Accel-Sim~\cite{khairyAccelSim2020} extends GPGPU-Sim~\cite{bakhodaGPGPUSim2009} with an updated performance model, a correlator and a microbenchmark-based tuner, which lower its error on a Volta GPU. \mbox{Accel-Sim-J}~\cite{huangRepurpose2025} adapts it to Jetson and Ampere GPUs. Gutierrez et al.~\cite{gutierrezLost2018} show that simulating an intermediate language adds error against hardware. \name{} also executes an intermediate language, \ac{PTX}, but Mesa lowers it with passes that imitate the GPU's \ac{SASS} (Section~\ref{sec:arco_other}). Other simulators model CPU-GPU systems~\cite{ubalMulti2Sim2012,powerGem5gpu2015}, AMD GPUs~\cite{sunMGPUSim2019,baruahNaviSim2022}, GPU power~\cite{kandiahAccelWattch2021} and rasterization~\cite{delbarrioATTILA2006,arnauTEAPOT2013,gubranEmerald2019,sembrantGraphics2017}. None of these simulators models ray-tracing hardware.

\name{} extends \vsim{}~\cite{saedVulkanSim2022} as Accel-Sim extended GPGPU-Sim. \vsim{} enabled proposals for prefetching~\cite{chouTreelet2023,ttp2026}, treelet-based and cooperative traversal~\cite{treeletAccelRT2025,coopRT2025}, other tree traversals~\cite{haTTA2024}, 3D Gaussian rendering~\cite{grtx2026} and collision detection~\cite{roboGPU2026}. Related proposals predict intersections~\cite{liuIntersectionPrediction2021}, extend the \ac{RT} unit to hierarchical search~\cite{barnesExtending2024}, reuse it for page walks~\cite{fengHeliostat2025} and move traversal near memory~\cite{saedRayN2025}. \name{} gives such studies a GPU-validated \ac{RT} pipeline, glTF scenes and animated sequences.

Dedicated ray-tracing architectures predate the \ac{RT} cores of GPUs~\cite{schmittlerSaarCOR2002,woopRPU2005,spjutTRaX2009,nahTI2011,leeSGRT2013,nahRayCore2014}. Keely~\cite{keelyReduced2014} proposed a reduced-precision traversal unit inside a GPU. Dual streaming~\cite{shkurkoDual2017} and Mach-RT~\cite{vasiouMachRT2022} reorder the memory accesses of ray tracing, and a compressed wide \ac{BVH} cuts its memory traffic~\cite{ylitieEfficient2017}. Open-source hardware includes the RISC-V GPUs Vortex~\cite{tineVortex2021} and Skybox~\cite{tineSkybox2023} and the ray-tracing datapath RayFlex~\cite{shenRayFlex2025}. In contrast, \name{}'s \ac{RT} unit models NVIDIA's undocumented \ac{RT} core.

Microbenchmarks have exposed undocumented parts of NVIDIA GPUs from the GT200 to Turing~\cite{wongDemystifying2010,meiDissecting2017,jiaDissectingVolta2018,jiaDissectingTuring2019}. Huerta et al.~\cite{huertaDissecting2025} reverse-engineer the cores of recent NVIDIA GPUs and validate their model against an RTX~A6000. Pan et al.~\cite{panRayByRay2026} measure how an RTX~5090's \ac{RT} core admits warps and propose per-ray resource management. \name{}'s \ac{RT} unit, which we built from measurements of an Ampere GPU, also manages resources at ray granularity. On CPUs, uops.info~\cite{abelUops2019} and nanoBench~\cite{abelNanoBench2020} characterize x86 instructions and caches. Aila and Laine~\cite{ailaUnderstanding2009} compared the measured speed of software ray traversal on GPUs with a simulator that bounds it. To our knowledge, no earlier work builds a simulator's \ac{RT} pipeline from measurements of a commercial \ac{RT} core.

Learned models automate parts of performance modeling. Ithemal~\cite{mendisIthemal2019}, SimNet~\cite{liSimNet2022} and Concorde~\cite{nasresfahanyConcorde2025} learn performance models of CPUs. DiffTune~\cite{rendaDiffTune2020} learns the parameters of an x86 basic-block simulator from end-to-end measurements. In contrast, we fit \name{}'s parameters to microbenchmarks that each isolate one mechanism, never to scenes.

Section~\ref{sec:cal_agents} discusses the agentic loops closest to ours~\cite{romeraParedesFunSearch2023,novikovAlphaEvolve2025,guptaArchAgent2026,cuiCHIA2026}. Beyond these loops, \ac{LLM} agents have assisted design space exploration in gem5~\cite{fuGem52025} and generated simulators of DNN accelerators~\cite{xiaSimulatorCoder2026}. ArchEval~\cite{wangArchEval2026} benchmarks such agents, and Chang et al.~\cite{changLarge2025} propose an \ac{LLM}-driven framework for architecture design.

%% file: tex/8_conclusions.tex
\section{Conclusions}\label{sec:conclusions}

\name{} extends \vsim{}, which enabled cycle-level research on \ac{RT} hardware. \name{} includes functional correctness changes, so it traces as many rays as the GPU, to within \raysLbnFinal{} on average. To our knowledge, its \ac{RT} unit is the first built from measurements of a commercial \ac{RT} core and validated against it. We calibrate \name{} against an NVIDIA \card{} in a loop in which \ac{LLM} agents propose changes that we test on private workloads. On LumiBench at $128\times128$, the resolution that its authors simulate, \vsim{} with this GPU's public specifications predicts frame cycles with an average error of \mapeLumiProgUP{}, compared to \mapeLumiProgA{} for \name{}. \name{} also loads glTF scenes from any source, including animated game sequences. On \numGltf{} of these scenes at $256\times256$, its average error is \mapeGltfA{}.

With \ac{LLM} agents in the loop, the modeling effort shifts toward guiding them and verifying their changes. The calibration and verification rules, microbenchmarks and benchmark scenes that this effort produces carry over from one GPU to the next. We will release them as open source with \name{} and \tracer{}, and refine them as we model other modern GPUs and future ones. We hope that these tools encourage more academic research on \ac{RT} hardware and help shape its next generations.